\documentclass[a4paper,UKenglish,cleveref,autoref,thm-restate,nolineno]{socg-lipics-v2021}
\hideLIPIcs
\usepackage{xspace}
\usepackage{todonotes}
\makeatletter
\@for\@tempa:=lemma,corollary,proposition,exercise,definition,conjecture,observation,example,note,remark,claim\do{%
  \expandafter\let\csname c@\@tempa\endcsname\c@statement
  \expandafter\edef\csname the\@tempa\endcsname{\noexpand\arabic{\@tempa}}%
  \expandafter\edef\csname theH\@tempa\endcsname{\noexpand\arabic{\@tempa}}}
\makeatother
\theoremstyle{definition}
\newcommand{\procedurename}{}
\newtheorem*{namedprocedure}{\protect\procedurename}

\AddToHook{env/procedure/before}{\par\addvspace{\medskipamount}\hrule height 0.4pt\nobreak}
\AddToHook{env/procedure/after}{\par\nobreak\hrule height 0.4pt\addvspace{\medskipamount}}
\newcommand{\eps}{\varepsilon}
\newcommand{\grid}{G}
\newcommand{\forest}{F}
\newcommand{\Hc}{\mathcal H}
\newcommand{\Pcal}{\mathcal W}
\newcommand{\tildeO}{\tilde O}
\newcommand{\diam}{\operatorname{diam}}
\newcommand{\topof}{\operatorname{top}}
\newcommand{\cross}{\texttt{cross}\xspace}

\newcommand{\link}{\texttt{link}\xspace}
\newcommand{\unlink}{\texttt{unlink}\xspace}
\newcommand{\WS}{$(1/\eps)$-well-separated\xspace}
\newcommand{\lone}[1]{\lVert#1\rVert_1}

\makeatletter\@mparswitchfalse\makeatother
\newcommand{\propref}[1]{\hyperref[#1]{(P\ref*{#1})}}
\newcommand{\casename}[1]{\textnormal{\scshape #1}}
\NewDocumentCommand{\casejoin}{}{\hyperref[case:join]{\casename{join}}\xspace}
\NewDocumentCommand{\caseadd}{}{\hyperref[case:add]{\casename{add}}\xspace}
\NewDocumentCommand{\casecut}{}{\hyperref[case:cut]{\casename{cut}}\xspace}
\NewDocumentCommand{\caseremove}{}{\hyperref[case:remove]{\casename{remove}}\xspace}

\title{Near-Tight Dynamic Well-Separated Pair Decompositions on Grids and Unit Disk Graphs}
\titlerunning{Dynamic WSPDs on Grids and Unit Disk Graphs}

\author{Sarita de Berg}{IT University of Copenhagen, Denmark}{debe@itu.dk}{https://orcid.org/0000-0001-5555-966X}{}
\author{Ivor van der Hoog}{IT University of Copenhagen, Denmark}{ivva@itu.dk}{
https://orcid.org/0009-0006-2624-0231}{}
\author{Eva Rotenberg}{IT University of Copenhagen, Denmark}{erot@itu.dk}{
https://orcid.org/0000-0001-5853-7909}{}
\author{Johanne Müller Vistisen}{IT University of Copenhagen, Denmark}{jomy@itu.dk}{https://orcid.org/0009-0007-3008-3061}{}
\authorrunning{S. de Berg, I. van der Hoog, E. Rotenberg, and J. Müller Vistisen}

\Copyright{S. de Berg, I. van der Hoog, E. Rotenberg, and J. Müller Vistisen}
\funding{This research was supported by Danmarks Frie Forskningsfond Case no. 10.46540/3160-00020B and Case no. 10.46540/4251-00004B, and
the VILLUM Foundation grant (VIL37507).
}

\begin{document}
\maketitle
\begin{abstract}
We study fully dynamic well-separated pair decompositions (WSPDs) for two graph classes: grid graphs (subgraphs of the $\mathbb{Z}\times\mathbb{Z}$ grid) and unit disk intersection graphs. 
We explicitly maintain a $(1/\varepsilon)$-WSPD of the vertices/disks. Let $N$ denote the current number of vertices or disks.
Inserting an edge or disk may join $O(1)$ components. Let $n$ and $m$ denote the sizes of the largest and second largest of these ($m = 0$ if there is only one component). We define $n$ and $m$ analogously for deletion.

For grid graphs, our dynamic $(1/\varepsilon)$-WSPD has size $O(\varepsilon^{-2}N\log N)$. 
The update time for insertion and deletion of vertices and edges from the grid is amortised $O((\varepsilon^{-1}\sqrt n +\varepsilon^{-2}m)\log^2 N)$.

For unit disk intersection graphs, the size of our dynamic $(1/\varepsilon)$-WSPD is $O(\varepsilon ^{-4} N \log N)$.  
The time to insert or delete a disk is amortised $O(\varepsilon^{-8}(\rho+\sqrt n+m)\log^2 N)$, where
$\rho$ is the update time of an explicit dynamic $(1/\varepsilon)$-WSPD for points in the Euclidean plane.

For both graph classes, we provide a complementary lower bound: for all $(n, m)$ and sufficiently small $\varepsilon$, there exists a pair of graphs that differ by exactly one edge or disk, such that their WSPDs must differ by $\Omega(\min\{nm,\varepsilon^{-1}\sqrt n+\varepsilon^{-2}m\})$ pairs.
\end{abstract}

\newpage
\section{Introduction}

\begin{figure}[b]
    \centering
    \includegraphics{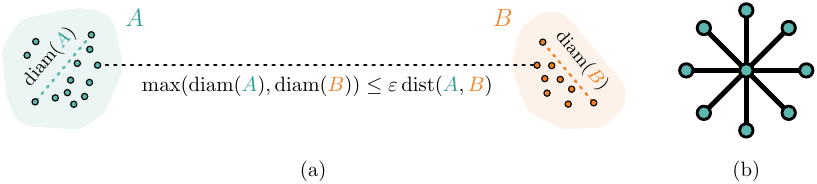}
    \caption{(a) \WS point sets $A$ and $B$.
  (b) Any two leaves are at distance $2$. A set with two leaves
has diameter $2$, so for $\eps<1$ a well-separated pair covers
at most one leaf pair.}
    \label{fig:intro}
\end{figure}

Two point sets are \WS, for $0<\eps\leq 1$,  if their diameters are at most $\eps$ times the distance between the sets (see Figure~\ref{fig:intro}(a)).
A \emph{$(1/\eps)$-well-separated pair decomposition} (or $(1/\eps)$-WSPD) consists of \WS pairs such that for every two distinct points $a,b$, there 
is exactly one pair with $a$ in one set and $b$ in the other.
Trivially, if the point set has $N$ points, one can create a $(1/\eps)$-WSPD of size $O(N^2)$ by making a pair $(\{a\}, \{b\})$ for every unordered point pair $(a, b)$.
The goal is to have fewer pairs.

WSPDs have many applications in computational geometry including for nearest-neighbour
problems~\cite{CallahanK95,Chan08,GaoZ05,GovindarajanLMZ06,OhS26},
dynamic closest pairs~\cite{CallahanK95SODA},
approximate minimum spanning trees~\cite{CallahanK93},
spanners~\cite{NarasimhanS07},
Delaunay triangulations~\cite{BuchinM11},
distance oracles~\cite{GaoZ05},
diameter approximation~\cite{GaoZ05},
and Fr\'echet distance~\cite{AronovHKWW06,BringmannM16,DriemelH13,DriemelHW12}.
Surveys are given by Smid~\cite{Smid18}, by Narasimhan and
Smid~\cite[Chapters~9--10]{NarasimhanS07}, and by
Har-Peled~\cite[Chapter~3]{Har-Peled11}.

\subparagraph{Constructing WSPDs.}
Callahan and Kosaraju~\cite{CallahanK92,CallahanK95} introduced the $(1/\eps)$-WSPD.
For a set of $N$ points in $\mathbb R^d$, their algorithm computes a
$(1/\eps)$-WSPD with $O(\eps^{-d}N)$ pairs in
$O(N\log N+\eps^{-d}N)$ time for fixed $d$.
For fixed $d$ and $\eps$, Chan~\cite{Chan08} gives a linear-time
algorithm when the ratio of the largest to the smallest distance
is polynomial in $N$.
Talwar~\cite{Talwar04} and Har-Peled and Mendel~\cite{Har-PeledM06}
extend the construction to metrics of bounded doubling dimension.
Further results include output-sensitive algorithms~\cite{BuchinCHKLPRW26} and external memory algorithms~\cite{GovindarajanLMZ06}.

\subparagraph{Graph WSPDs.} Another natural setting for WSPDs is the shortest-path metric of a
graph. The graph class matters, since an $N$-vertex star with unit-length edges requires $\Omega(N^2)$ pairs for $\eps<1$
(Figure~\ref{fig:intro}(b)).
For a $c$-packed graph on $N$ vertices in $O(1)$ dimensions, Deryckere, Gudmundsson, van Renssen, Sha, and Wong~\cite{DeryckereGRSW25} construct a $(1/\eps)$-WSPD
with $O(c^3\eps^{-1}N)$ pairs in
$O(cN\log N+c^3\eps^{-1}N)$ time.
For a $\lambda$-low-density graph on $N$ vertices in the plane,
Gudmundsson and Wong~\cite{GudmundssonW26} construct a $(1/\eps)$-WSPD
with $O(\lambda^2\eps^{-4}N\log N)$ pairs in
$O(\lambda^2\eps^{-4}N\log^2 N)$ expected time.
For $N$ unit disks, Gao and Zhang~\cite{GaoZ05} bound both the
number of pairs in a $(1/\eps)$-WSPD and its construction time by
$O(\eps^{-4}N\log N)$. Har-Peled, Raichel, and
Robson~\cite{Har-PeledRR25} reduce the number of pairs to
$O(\eps^{-2}N\log N)$.
In recent preprints, concurrent with and independent of this work, Gao~\cite{Gao26} constructs for constant $\eps$ a $(1/\eps)$-WSPD with $O(N)$
pairs in $O(N^2\log^2 N/\log\log N)$ time, and
de Berg, Gudmundsson, and Wong~\cite{deBergGW26}
construct, for connected unit disk intersection graphs and $\eps\le1/2$, a $(1/\eps)$-WSPD with $O(N\eps^{-2}\log(1/\eps))$ pairs
in $O(N\log N+N\eps^{-2}\log(1/\eps))$ time.

\subparagraph{Dynamic WSPDs.}
Historically, Callahan and
Kosaraju~\cite{callahan1995dealing,CallahanK95SODA} claimed to maintain
a $(1/\eps)$-WSPD of a $d$-dimensional point set in $O(\log n)$ time
per insertion or deletion for fixed $d$ and $\eps$.
However, a recent preprint~\cite{deBergCHR26} points to serious errors in this construction.
Fischer and Har-Peled~\cite{FischerH05} use a randomly shifted
compressed quadtree to maintain a $(1/\eps)$-WSPD with
$O(\eps^{-d}n)$ pairs on a Word-RAM, taking
$O(\eps^{-d}(\log n+\log\eps^{-1})\log n)$ time per update with high
probability.
Park and Mount~\cite{ParkM13} take $O(m+\log n)$ amortised time per insertion or deletion, where $m$
counts the pairs created or deleted, respectively (note that $m\le n$).
Gao, Guibas, and Nguyen~\cite{GaoGN06} represent a $(1/\eps)$-WSPD
with $O(\eps^{-d}n)$ pairs with update time $O(\eps^{-d}\log\alpha)$, where $\alpha$ is the spread of the
point set.
In this paper, we study dynamic WSPDs in graphs.
To our knowledge, no prior work studied WSPDs for any dynamic graph.

\subparagraph*{(Dynamic) Unit disk intersection graphs.}
Although the intersection graph of $n$ unit disks can have $\Theta(n^2)$
edges, many problems can be solved in subquadratic (i.e. $o(n^2)$) time.
For unweighted unit disk intersection graphs, Chan and Skrepetos~\cite{ChanS16} compute the diameter in slightly subquadratic time, which can be improved using 
approximation~\cite{ChangGL24}, or randomisation~\cite{ChanCGKLZ25}. 
For unit disk intersection graphs where edges are  weighted by the Euclidean distance between the centres of their endpoint disks, there are near-linear-time algorithms
for single-source shortest paths~\cite{CabelloJ15,WangX20} and for approximating the diameter~\cite{ChanS19}. 

Dynamically, several algorithms for disk intersection graphs assume a
fixed bound $\Psi$ on the ratio of the largest to the smallest radius.
That is, there is a fixed $\Psi$ and disks may be inserted
and deleted as long as their radii lie in $[1, \Psi]$.
Setting $\Psi=1$ gives a unit disk intersection graph. In this case,~\cite{BaumannKKKMRS24} maintains a connectivity data structure in $O(\log^2 n)$
amortised time per update and $O(\log n/\log\log n)$ worst-case time
per connectivity query. For fixed $\eps$,~\cite{deBergHRVW26} maintains
a $(1+\eps)$-spanner with $O(n)$ edges in $O(\log^4 n)$ expected
amortised time per update.
We consider maintaining a $(1/\eps)$-WSPD a natural next step.

\begin{figure}
    \centering
    \includegraphics{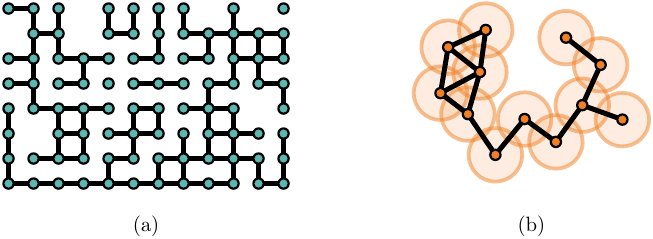}
    \caption{A grid graph (a) and a unit disk intersection graph (b).}
    \label{fig:intro-graphs}
\end{figure}

\subparagraph*{Contributions.}
We give the first dynamic WSPD for grid graphs and unit disk intersection graphs (Figure~\ref{fig:intro-graphs}). We first
focus on the more restricted setting of grid graphs.

\begin{restatable}{theorem}{adaptivethm}\label{thm:adaptive}
We can dynamically maintain an explicit $(1/\eps)$-WSPD of an $N$-vertex grid graph $\grid$ of size $O(\eps^{-2}N\log N)$ using $O(\eps^{-2}N\log N)$ space subject to vertex and edge updates.
Initialisation takes $O(\eps^{-2}N\log^2 N)$ time.
The amortised update times are:
\begin{enumerate}[(i)]
 \item Inserting an edge between components of sizes $n\ge m$, or deleting an edge that splits a component into sizes $n\ge m$: $O(\eps^{-1}\sqrt{n\log n}\log N+\eps^{-2}m\log n\log N+\log^2 N)$.
 \item Deleting an edge while its component stays connected, where $n$ is the size of that component: $O(\eps^{-1}\sqrt{n\log n}\log N+\log^2 N)$.
 \item Inserting an edge within a component: $O(\log^2 N)$.
 \item Inserting a vertex: $O(\log^2 N)$.
 \item Deleting a vertex: $O(\log^2 N)$ plus the time to delete the incident edges.
\end{enumerate}
\end{restatable}

We extend this to weighted intersection graphs of $N$ unit disks, and maintain an explicit $(1/\eps)$-WSPD of size $O(\eps^{-4}N\log N)$. We can insert or delete a disk in $\tildeO(\eps^{-8}(\rho+\sqrt n+m))$ amortised time, where $n$ and $m$ are the sizes of the largest and second largest components joined or split ($m=0$ if there is at most one), and $\rho$ is the update time of a black-box $(1/\eps)$-WSPD for Euclidean points (Theorem~\ref{thm:udg_time}).
For Euclidean point set WSPDs, sublinear update times are known on a Word-RAM~\cite{FischerH05},
or on a Real-RAM assuming bounded spread~\cite{GaoGN06}.

We present complementary lower bounds: a grid graph where after inserting an edge between two connected components of size $n$ and $m$ any $(1/\eps)$-WSPD must update $\Omega(\min\{nm,\eps^{-1}\sqrt n+\eps^{-2}m\})$ pairs (Theorem~\ref{thm:wspd-join-lower}). The same lower bound holds for the number of WSPD pairs removed
when we delete that edge. We also show an instance where, for every $(1/\eps)$-WSPD of subquadratic size, some deletion that keeps a component of size $n$ connected must change $\Omega(\eps^{-1}\sqrt n)$ pairs (Theorem~\ref{thm:wspd-remove-lower}). Both lower bounds carry over to unit disk graphs (Section~\ref{sec:lower-udg}).

\section{Preliminaries}\label{sec:prelim}

 We denote by $\grid$ an $N$-vertex grid graph, i.e. a subgraph of the $\mathbb{Z}\times\mathbb{Z}$ graph. 
 Until Section~\ref{app:adaptive}, which allows $N$ to vary, $N$ stays fixed. 
 For vertices $x,y$, we denote by $d_\grid(x,y)$ their shortest-path distance in $\grid$, or infinity if they are disconnected.
 For vertex sets $A,B$ we define their \emph{distance}
 $d_\grid(A,B)=\min\limits_{a\in A,b\in B}d_\grid(a,b)$ and the \emph{diameter}
 $\diam_\grid(A)=\max\limits_{a,a'\in A}d_\grid(a,a')$, which is zero for singletons.
 Finally, we fix some~$\eps \in (0, 1]$.

\begin{definition}[WSPD]\label{def:wspd}
Two vertex sets $A,B$ of $\grid$ are \WS if
$
\max \, \{\diam_\grid(A),\diam_\grid(B)\}\le\eps d_\grid(A,B).
$
A $(1/\eps)$-WSPD of $\grid$ is a collection of \WS pairs $(A_i,B_i)$ such that
for all distinct $a,b$ with $d_\grid(a,b)\neq\infty$, there is exactly
one index $i$ for which $a\in A_i$ and $b\in B_i$ (or $b\in A_i$ and $a\in B_i$).
We call $A_i$ and $B_i$ \emph{bags}. The two bags of a pair are nonempty, disjoint, and lie in the same connected component of~$\grid$.
\end{definition}

\subparagraph*{Representation.}
We construct an \emph{explicit} representation of the WSPD.
We have a list $W$ of stored bags, which may contain multiple copies of the same bag.
We store a $(1/\eps)$-WSPD of $\grid$ as a collection of pointer pairs
$(p,q)$, each representing the bag pair $(W[p],W[q])$.
For example, with $W=[A,B,C,D,A]$, the bag pairs $(A,B)$, $(A,C)$,
and $(A,D)$ can be stored as $(1,2)$, $(1,3)$, and $(5,4)$.
The first two pairs share the copy of $A$ at $W[1]$, while the third
uses the copy at $W[5]$.
The \emph{size} of the WSPD is the number of pairs.
The \emph{space usage} is the total space used by $W$, the pointer
pairs, and all auxiliary data structures.

Sharing bags across pairs is standard for WSPDs.
In the fair-split tree of Callahan and Kosaraju~\cite{CallahanK95}
and the compressed quadtree of Har-Peled~\cite[Chapter~2]{Har-Peled11},
each node represents the points in its subtree. A WSPD pair is given
by two nodes, and the same node may occur in several pairs. Our technical
pointer pairs definition enables the same sharing. We also store the
vertices of each bag explicitly and count every stored copy towards
the space usage.

\subparagraph*{The spanning forest.}
To maintain a $(1/\eps)$-WSPD, we maintain a spanning forest $\forest\subseteq\grid$. Each connected component of $\grid$ has one tree in $\forest$.
We write $d_\forest$ for the distance between vertices (or sets) in the shortest-path metric on $\forest$.
The \emph{forest diameter} $\diam_\forest(A)$ of a vertex set $A$ is its diameter under this metric.

\subparagraph*{Rooted trees.}
We arbitrarily root each tree $T$ at some vertex $r$.
For any vertex $x$ in $T$, its \emph{depth} is then $d_\forest(r,x)$, and parents and descendants are defined as usual.

\subparagraph*{Manhattan distance.}
Finally, we frequently use the \emph{Manhattan distance}.
Write $d_1(x,y)=\lone{x-y}$ and $d_1(A,B)=\min\limits_{a\in A,b\in B}d_1(a,b)$.
The ball $B_1(z,R)$ consists of the vertices of $\grid$ within Manhattan distance at most $R$ from $z$, and it contains $O(R^2)$ vertices.

The  Manhattan distance between a pair of bags is a lower bound on their distance in $\grid$, because the length of any path between two vertices in $\grid$ is at least the Manhattan distance.
The diameter in $\forest$ of a bag is an upper bound on its diameter in $\grid$.
\emph{Certified pairs} are pairs of our $(1/\eps)$-WSPD that adhere to these lower and upper bounds:

\begin{definition}\label{def:certified}
Consider a pair of bags $(A, B)$ that are part of the same connected component of $\grid$.
We call the pair  \emph{certified} if $\max\{\diam_\forest(A),\diam_\forest(B)\}\le\eps d_1(A,B)$.
\end{definition}
\begin{observation}\label{obs:certificate}
A certified pair is \WS in $\grid$.
\end{observation}

\section{Overview of the data structure}\label{sec:overview}
\begin{figure}
    \centering
    \includegraphics{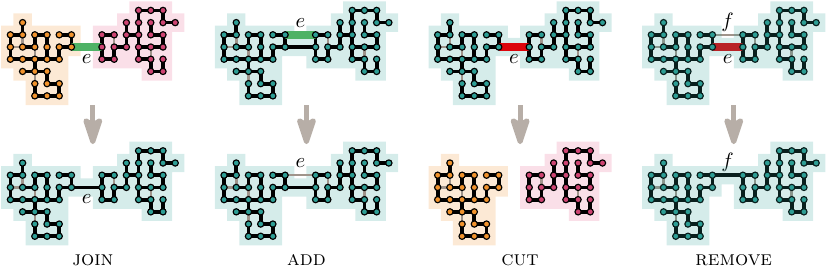}
    \caption{How $\forest$ changes during our four dynamic operations on $\grid$.
    Thick edges lie in $\forest$, thin light edges are the other edges of $\grid$, and each tree of $\forest$ has its own colour.}\label{fig:important-updates}
\end{figure}

Our goal is to maintain an explicit $(1/\eps)$-WSPD of $\grid$ under edge insertions and deletions.
The running time depends on the update type and on whether the update changes the number of connected components of $\grid$.
We distinguish four operations (see Figure~\ref{fig:important-updates}).
\begin{itemize}
    \item\label{case:join}\casename{join}: inserting an edge $e$ that joins two previously disjoint connected components.
    \item\label{case:add}\casename{add}: inserting an edge $e$ within a connected component.
    \item\label{case:cut}\casename{cut}: deleting an edge $e$ that splits an existing connected component into two.
    \item\label{case:remove}\casename{remove}: deleting an edge $e$ while its connected component remains connected.
\end{itemize}

\noindent
Our algorithm avoids maintaining a shortest-path data structure and instead uses a spanning forest $\forest$ of $\grid$ to certify pairs:
A bag's diameter in $\forest$ bounds its diameter in $\grid$ from above, while the Manhattan distance between two bags bounds their distance from below. 

We dynamically maintain this $\forest$ using the
dynamic connectivity data structure of Holm, de~Lichtenberg, and
Thorup~\cite[Section~3]{HolmLT01}. Since $\grid$ has $N$ vertices and at most $2N$ edges, the structure from~\cite{HolmLT01} uses $O(N\log N)$ space and supports edge updates in $O(\log^2 N)$ amortised time.
Starting from $N$ isolated vertices, we insert the initial edges in $O(N\log^2 N)$ time.

\subparagraph{Interfacing with existing data structures.}
Holm, de~Lichtenberg, and Thorup~\cite[Section~3]{HolmLT01} process each edge update to $\grid$ in $O(\log^2 N)$ amortised time.
Each update deletes at most one edge from $\forest$ (which we call an \unlink operation) and then inserts at most one edge into $\forest$ (which we call a \link operation).
Our four update types affect $\forest$ as follows: \casejoin{} invokes $\link$ once, \caseadd{} leaves $\forest$ unchanged, and \casecut{} invokes $\unlink$ once.
\caseremove{} may invoke one $\unlink$ followed by at most one $\link$.
Thus, to support the \casejoin, \caseadd, \casecut and \caseremove operations, we must also implement the \link and \unlink operations on $\forest$. 

\subparagraph{Our core idea.}
A natural approach is to build a single \emph{hierarchy} for each tree $T$ in $\forest$.
Our hierarchy, defined in Section~\ref{sec:hier}, is a tree of $O(|T|\log |T|)$ vertex sets called \emph{clusters}. The bound on their forest diameter decreases with depth.
Joining two trees and rebuilding their hierarchy would take time linear in their combined size.
We therefore partition each tree into connected \emph{pieces} of $O(\sqrt{N})$ vertices and maintain a hierarchy for each piece.
In Section~\ref{sec:pairing}, we construct a $(1/\eps)$-WSPD by traversing these hierarchies using standard techniques from~\cite{CallahanK95} and~\cite{Har-PeledRR25}.
Lemma~\ref{lem:hier} gives an upper bound on the forest diameter of each cluster and a lower bound on its number of vertices. During the traversal, we use these bounds to show that a cluster pair is certified and hence \WS.

In Section~\ref{sec:updates}, we show that each $\link$ or $\unlink$ can be supported by replacing constantly many pieces.
We build hierarchies for the new pieces and use them to extract the new \WS pairs.
We also revisit every piece of the smaller tree before \casejoin{} or after \casecut{}.
Through this, we prove our main theorem for grid graphs, with running times in terms of $N$. Section~\ref{app:adaptive} sharpens these bounds in terms of $n$.
Section~\ref{app:wspd-update-lower-bounds} proves our lower bounds, and Section~\ref{sec:udg} extends our results to unit disk graphs.

\section{A hierarchy of clusters}\label{sec:hier}
We define a \emph{hierarchy} $\Hc(T)$ for a (sub)tree $T$ in the forest $\forest$.
This hierarchy has several \emph{levels}, and at each level partitions $T$ into parts that we call \emph{clusters}.
At level $0$, each vertex forms its own cluster.
At level $k\ge1$, we combine clusters from level $k-1$ into larger ones.
Let $T$ be rooted at a vertex $r$. 
The hierarchy of $T$ is built such that at level $k$, the vertices are grouped by their tree distance from the root.
Furthermore, a level-$k$ cluster is connected, has diameter less than $2^{k+2}$, and (unless it is the whole tree) contains at least $2^k$ vertices. 

\begin{figure}[t]
    \centering
    \includegraphics{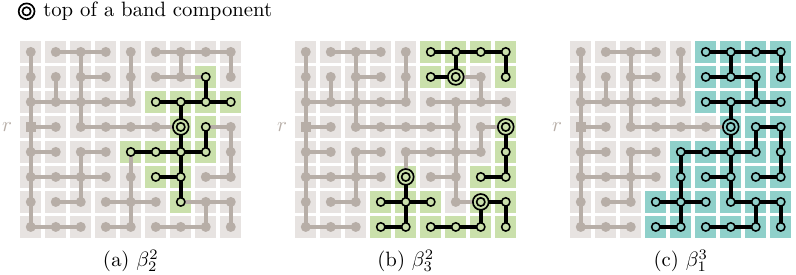}
    \caption{The bands of a tree $T$ rooted at $r$ (square).
    (a) $\beta_2^2$ is the third level-$2$ band. It has only one band component.
    (b) $\beta_3^2$ has four different band components.
    (c) $\beta_1^3$ combines $\beta_2^2$ and $\beta_3^2$.}
            \label{fig:bands}
\end{figure}

The construction of the hierarchy starts by introducing \emph{bands}. 
For a fixed level $k$, the first band contains all vertices at distances $0,\ldots,2^k-1$, the second those at distances $2^k,\ldots,2^{k+1}-1$, and so on.
These bands are numbered from $0$, and we denote the band $j$ of level $k$ by
$\beta_j^k=\{x\in T \mid j\cdot2^k\le d_\forest(r,x)<(j+1)\cdot2^k\}$ (see Figure~\ref{fig:bands}).

\begin{figure}[!b]
    \centering
    \includegraphics{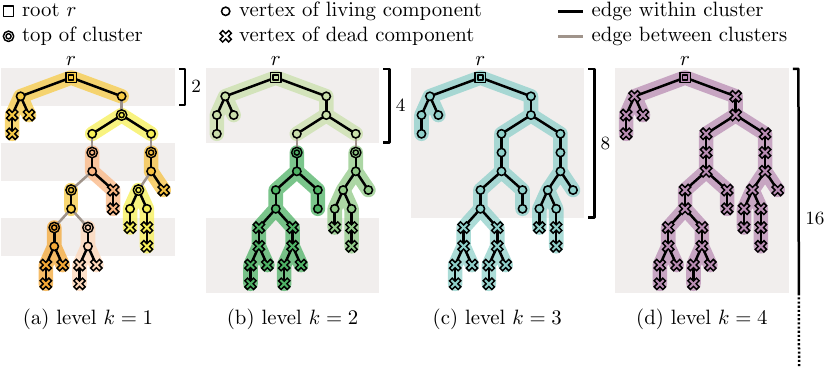}
    \caption{A hierarchy with its different levels, their band components and the resulting clusters.
    A dead component is marked by cross vertices, and living components have circles as vertices.}
            \label{fig:components}
\end{figure}

\begin{figure}
    \centering
    \includegraphics{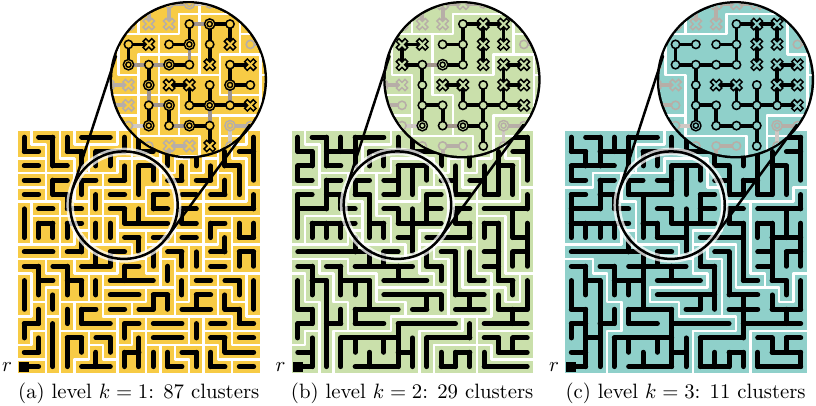}
    \caption{The clusters at levels $1$ to $3$ of the hierarchy $\Hc(T)$ of a tree $T$ rooted at $r$ (square).
    Black edges lie within a cluster, and grey edges, shown in the magnified regions, join different clusters.
    Filled circles are vertices of living band components and crosses are vertices of dead ones; double circles are tops of clusters.}
            \label{fig:clusters}
\end{figure}

Within each band $\beta_j^k$, consider all vertices in the band and the edges between them.
These edges, in isolation, form connected components that we call  \emph{band components} (Figure~\ref{fig:bands}).
Each band component has a unique vertex closest to the root, since the path between
two such vertices inside the band component must contain a vertex closer to the root.
We call this unique vertex the band component's \emph{top}.
All other vertices of the band component are descendants of its top. Thus, a band component in $\beta_j^k$ can be defined as all of the descendants of its top that lie in $\beta_j^k$.
To form clusters, we distinguish band components that reach the next band from those whose branches end within the current band:

\begin{definition}[Figure~\ref{fig:components}]\label{def:living}
If $k=0$, every band component is \emph{living}.
At level $k\ge1$, a band component in $\beta_j^k$ is \emph{living} if there exists a band component in $\beta_{j+1}^k$ such that there is an edge between these two components in $T$.
Otherwise it is \emph{dead}.
\end{definition}
In other words, for $k\ge1$ a band component is dead precisely when its top has no descendant in $\beta_{j+1}^k$.
We form clusters by attaching each dead component to its incident living component:

\begin{definition}[Figure~\ref{fig:clusters}]\label{def:clusters} 
At level~$k$, each living band component in $\beta_j^k$ forms a
\emph{cluster} with all adjacent dead band components in $\beta_{j+1}^k$.
If the root's band component is dead, $T$ is the only cluster.
A cluster's \emph{top} is its vertex closest to the root $r$.
\end{definition}

\begin{definition}\label{def:hier}
The \emph{hierarchy} $\Hc(T)$ consists of these clusters at levels $0,\ldots,\lceil\log |T|\rceil$.
\end{definition}

At level $0$ each vertex forms its own cluster, and at level $\lceil\log |T|\rceil$ the only cluster is $T$.

\begin{lemma}\label{lem:hier}
For a tree or subtree $T$ in $\forest$ with hierarchy $\Hc(T)$, the level-$k$ clusters partition~$T$ for each $k=0,\ldots,\lceil\log |T|\rceil$.
Moreover, each cluster $C$ is connected and:
\begin{enumerate}[(P1)]
 \item\label{it:P1} for $k\ge1$, $C$ is a union of level-$(k-1)$ clusters.
 \item\label{it:P2} $\diam_\forest(C)<2^{k+2}$, and each vertex has Manhattan distance less than $2^{k+1}$ to the~top.
 \item\label{it:P3} Unless $C=T$, we have $|C|\ge2^k$ and $\diam_\forest(C)\ge2^k-1$.
\end{enumerate}
\end{lemma}

\begin{proof}
We begin by arguing that clusters are connected and partition $T$.
If, at level $k$, the band component containing the root of $T$ is dead, then all of $T$ is one cluster.
Otherwise, every band component that is dead lies in a band $\beta_{j+1}^k$ for some $j$.
The top of the band component has depth $(j+1)2^k$, so its parent lies in $\beta_j^k$.
Each node has only one parent, so a dead band component attaches to exactly one living band component.
The resulting clusters are thereby connected and partition $T$.
Next, we show the three properties of the lemma.

\subparagraph{\propref{it:P1}.} We show that every level-$(k-1)$ cluster is contained in a level-$k$ cluster.
This holds for $k=1$ because level-$0$ clusters are singletons.
For $k>1$, recall that $\beta_j^k=\beta_{2j}^{k-1}\cup\beta_{2j+1}^{k-1}$.
Let $L$ be the living band component defining a level-$(k-1)$ cluster.
If $L$ lies in $\beta_{2j}^{k-1}$, it and its attached dead band components form a connected subtree within $\beta_j^k$.
They therefore lie in one band component, and hence one cluster, at level $k$.
Otherwise, $L$ lies in $\beta_{2j+1}^{k-1}$.
Its attached dead band components lie in $\beta_{2j+2}^{k-1}$ and have no children in $\beta_{2j+3}^{k-1}$.
Combining the bands $\beta_{2j+2}^{k-1}$ and $\beta_{2j+3}^{k-1}$ into $\beta_{j+1}^k$ leaves these dead band components unchanged.
Their tops still have parents in $L$, so they attach to the band component of $\beta_j^k$ containing $L$.
Thus the entire level-$(k-1)$ cluster is contained in a single level-$k$ cluster.
In the special case where the level-$(k-1)$ cluster is formed from a dead band component containing the
root, all vertices lie in $\beta_0^{k-1}\subseteq\beta_0^k$, so the only level-$k$ cluster is equal to $T$.

\subparagraph{\propref{it:P2}.} A cluster with top at depth $j\cdot2^k$ lies in $\beta_j^k\cup\beta_{j+1}^k$, so the distance from every vertex to its top is less than $2^{k+1}$.
Furthermore, any two vertices are at distance less than~$2^{k+2}$.

\subparagraph{\propref{it:P3}.} Level-$0$ clusters are singletons.
At level $k\ge1$, a cluster other than $T$ contains a living band component in some $\beta_j^k$.
That band component has a child in $\beta_{j+1}^k$, so it contains a path from depth $j2^k$ to depth $(j+1)2^k-1$.
This path has $2^k-1$ edges.
\end{proof}

\begin{observation}\label{obs:hierarchy-tree}
By \propref{it:P1}, the hierarchy $\Hc(T)$ can be viewed as a rooted tree: the parent of each level-$k$ cluster (except for the last level) is the unique level-$(k+1)$ cluster containing it.
\end{observation}

 \section{Maintaining a partition into pieces}\label{sec:pieces}

In this section, we discuss how to partition the vertices of a (sub)tree $T$ in $F$ into subtrees called \emph{pieces}. We then show how to maintain these pieces and a hierarchy for each piece.

\begin{definition}
A \emph{piece} $P$ is a connected subset of the vertices of a tree in $\forest$ with at most $4\lceil\sqrt N\rceil$ vertices.
Its \emph{piece hierarchy} is the hierarchy $\Hc(P)$. 
\end{definition}
For convenience, we extend the hierarchy $\Hc(P)$ to level $\lceil\log(4\lceil\sqrt N\rceil)\rceil$
by adding a level consisting of one cluster equal to $P$ at each level above $\lceil \log |P| \rceil$.
For each cluster in the hierarchy, we store its level, its top vertex, and its parent and children.

\begin{definition}\label{def:piecepartition}
A \emph{piece partition} of a (sub)tree $T$ in $\forest$ consists of pieces that partition~$T$, where each piece has at least $\lceil\sqrt N\rceil$ and at most $4\lceil\sqrt N\rceil$ vertices.
If $|T|<\lceil\sqrt N\rceil$, use $T$ as the only piece.
A piece partition of $\forest$ consists of a piece partition per tree in $\forest$.
\end{definition}

\begin{lemma}\label{lem:piecepartition}
For a (sub)tree $T$ in $\forest$, we can construct a piece partition in $O(|T|)$ time.
\end{lemma}
\begin{proof}
If $|T|<\lceil\sqrt N\rceil$, use $T$ as one piece.
Otherwise, root $T$ arbitrarily and run a depth-first search.
The depth-first search explores for each vertex $v$ first its children and then reports some set $A_v$ of vertices to the parent of $v$. Let $B_v$ be the union of $\{v\}$ and the sets returned by the children of $v$. Then the vertex $v$ reports $A_v := B_v$ if $|B_v| < \lceil\sqrt N\rceil$; otherwise we output~$B_v$ as a piece and report $A_v = \emptyset$.

Every set $A_v$ has fewer than $\lceil\sqrt N\rceil$ vertices. Since
$T$ has maximum degree four, every output piece has at most
$1+4(\lceil\sqrt N\rceil-1)\le4\lceil\sqrt N\rceil$ vertices.
If the root reports a non-empty set, we merge it into an adjacent piece.
That piece was created at a non-root vertex, which has at most three
children, so the merged piece also has at most
$4\lceil\sqrt N\rceil$ vertices.
We pass each set $A_v$ as a linked list with its size, so $v$ concatenates the lists of its children in constant time each.
All pieces are connected, and the depth-first search takes $O(|T|)$ time.
\end{proof}

\begin{lemma}\label{lem:piece-hierarchy}
For a piece $P$, we can construct $\Hc(P)$ in $O(|P|\log N)$ time and space.
\end{lemma}
\begin{proof}
Root $P$ arbitrarily and use a depth-first search to compute all vertex
depths. For each $k=0,\ldots,\lceil\log|P|\rceil$, scan the edges of
$P$. Edges whose endpoints lie in the same level-$k$ band determine the
band components, while edges between consecutive bands determine which
components are living and where the dead components attach. Hence the
level-$k$ clusters and their tops are constructed in $O(|P|)$ time.
Assign each vertex the cluster containing it at each level. The parent
of a cluster is then the next-level cluster containing its top. Finally,
for every remaining level up to
$\lceil\log(4\lceil\sqrt N\rceil)\rceil$, add one cluster equal to $P$.
There are $O(\log N)$ levels and at most $|P|$ clusters per level, so the
total time and space are $O(|P|\log N)$.
\end{proof}

\subsection{Maintaining the piece partitions and hierarchies}\label{sec:piece-maintenance}

If an update to $\grid$ does not affect the spanning forest $\forest$, then we also do not need to change its piece partition.
The only updates that affect the spanning forest $\forest$ are those that invoke the $\link$ and $\unlink$ operations, and it thus suffices to implement these two operations. 

\begin{figure}[t]
    \centering
    \includegraphics{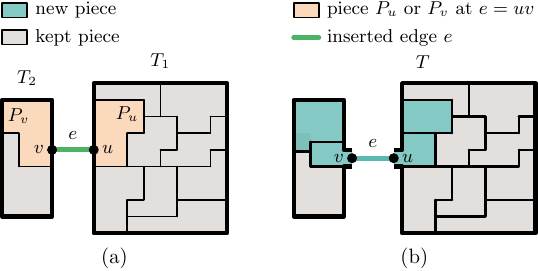}
    \caption{Inserting $e=uv$ into $\forest$ by $\link(uv)$.
    (a) The pieces $P_u$ and $P_v$ contain $u$ and $v$.
    (b) They are replaced by a piece partition of $P_u\cup P_v$.}
    \label{fig:partition-insert}
\end{figure}

\subparagraph*{\link{}$(uv)$.}
Let $P_u$ and $P_v$ be the pieces containing $u$ and $v$ (Figure~\ref{fig:partition-insert}).
The set $P_u\cup P_v$ is connected through $uv$ and has at most
$8\lceil\sqrt N\rceil$ vertices. Replace $P_u$ and $P_v$ by a piece partition of their union, and recompute their hierarchies in  $O(\sqrt N \log N)$ time using Lemmas~\ref{lem:piecepartition} and~\ref{lem:piece-hierarchy}.

\begin{figure}[b]
    \centering
    \includegraphics{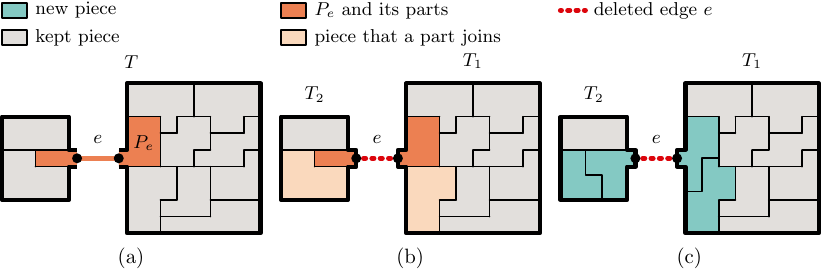}
    \caption{Deleting $e$ and repairing the piece partition.
    (a) The deleted edge $e$ lies in the piece $P_e$.
    (b) $P_e$ splits into two parts, which may have fewer than $\lceil\sqrt N\rceil$ vertices.
    (c) Each part joins a neighbouring piece, and their union is partitioned again.}
    \label{fig:partition-delete}
\end{figure}

\subparagraph*{\unlink{}$(uv)$.}
Let $P_u$ and $P_v$ be the pieces containing $u$ and $v$ (Figure~\ref{fig:partition-delete}). If
$P_u\neq P_v$, all pieces remain valid. Otherwise, deleting $uv$ splits
their common piece into two connected sets. For each set $X$, choose any
adjacent piece $Q$, if one exists, and compute a piece partition of
$X\cup Q$; if none exists, then $X$ itself becomes a new piece. Each
repartitioned set is connected and has at most
$8\lceil\sqrt N\rceil$ vertices.
We recompute its piece partition and their hierarchies (also for~$X$ if it becomes a piece by itself) in  $O(\sqrt N \log N)$ time using  Lemmas \ref{lem:piecepartition} and \ref{lem:piece-hierarchy}.

\begin{lemma}\label{lem:piece-maintenance}
We can maintain the spanning forest $\forest$, a piece partition of $\forest$, and the hierarchy of every piece using $O(N\log N)$ space. 
Initialisation takes $O(N\log^2 N)$ time.

An \caseadd takes $O(\log^2 N)$ amortised time, and a \casejoin, \casecut or \caseremove takes $O(\log^2 N)$ amortised time plus
$O(\sqrt N\log N)$ worst-case time.
\end{lemma}

\begin{proof}
Initialising the data structure from~\cite{HolmLT01} takes $O(N\log^2 N)$ time, and updating it takes $O(\log^2 N)$ amortised time. We construct
piece partitions of all trees of $\forest$ in $O(N)$ time by
\Cref{lem:piecepartition}, and their hierarchies in $O(N\log N)$ time
and space by \Cref{lem:piece-hierarchy}.
Each \link or \unlink operation takes $O(\sqrt N\log N)$ worst-case time.
A \casejoin invokes one \link, an \caseadd none, a \casecut one \unlink, and a \caseremove at most one \unlink and one \link.
\end{proof}

\section{Constructing and maintaining the WSPD}\label{sec:pairing}\label{sec:static}
We now use the piece partition and the hierarchies of Section~\ref{sec:pieces} to construct and maintain our $(1/\eps)$-WSPD. The clusters in our hierarchies form the bags of our WSPD.
We do this with a recursive algorithm, which we initially apply to every pair of pieces in the same tree. We also pair each piece with itself.
For two input clusters, our algorithm uses their levels and tops to test in constant time whether their pair is certified.
If the test succeeds, it adds the pair to the WSPD; otherwise, it continues with the children of the two clusters.
After an update, we use this algorithm to reconstruct the pairs involving the changed pieces and, in \casejoin and \casecut, the pairs between the two trees that the update joins or separates.
The main task is to bound the number of recursive calls during construction and updates. 

\subsection{Constructing the WSPD}\label{sec:static_construct}

We first give the separation test used by the recursive algorithm which, if the test succeeds, guarantees that a pair of clusters is \WS.
Rather than computing the diameter of each cluster and the distance between them, we use their level and the distance between their tops as a proxy. 
For a cluster $C$, write $\topof(C)$ for its top.
Let $C,D$ be level-$j$ clusters in the same tree of $\forest$.
By \propref{it:P2} of Lemma~\ref{lem:hier}, each has forest diameter less than~$2^{j+2}$, and every vertex has Manhattan distance less than $2^{j+1}$ to its cluster's top.
We thus have that
$d_1(C,D)\ge d_1(\topof(C),\topof(D))-2^{j+2}$.
In particular, our separation test verifies whether
\[ 
d_1(\topof(C),\topof(D))\ge 2^{j+3}/\eps \text{, which implies } d_1(C,D)\ge 2^{j+3}/\eps-2^{j+2}\ge 2^{j+2}/\eps.
\]
If this test passes, the pair is certified and thus \WS in $\grid$  (see Observation~\ref{obs:certificate}).
This test uses only the two stored tops and their common level, so it takes constant time.

Our recursive algorithm, \cross, derives our WSPD pairs. 
For input clusters $C,D$, $\cross(C,D)$ returns a list of pairs such that for every vertex pair $c,d$ with $c \in C$ and $d \in D$ some pair in the list includes $c$ and $d$. We say that this pair \emph{covers}~$c,d$.
We allow $C=D$.  
Let $C,D$ be level-$j$ clusters belonging to pieces of the same tree of $\forest$;
then $\cross(C,D)$ proceeds as follows.
Suppose first that $C\neq D$.
If $j=0$, the inputs are distinct singletons, so their pair is certified, and we output $(C,D)$.
For $j > 0$, apply the separation test above.
If it succeeds, output $(C,D)$ and stop.
Otherwise, call $\cross(A,B)$ for every child $A$ of $C$ and every child $B$ of $D$.
If $C=D$ and $j=0$, then $C$ is a singleton, so output nothing.
Otherwise, call $\cross(A,B)$ for every unordered pair of children $A,B$ of $C$, including $A=B$.

\subparagraph{Static initialisation.}
We first show a static algorithm to construct a WSPD that receives as input $\forest$, a piece partition of $\forest$, and the hierarchy for each piece.
Recall that for convenience, each hierarchy $\Hc(P)$ is extended to level $\lceil\log(4\lceil\sqrt N\rceil)\rceil$.
Given this input, iterate over each tree $T$ in $\forest$.
For every piece $P$ of $T$  call $\cross(P,P)$.
For every unordered pair of distinct pieces $P$ and $Q$, call $\cross(P,Q)$.
We call these the \emph{top-level calls}, which always have level-$\lceil\log(4\lceil\sqrt N\rceil)\rceil$ clusters as their input. The output of this static algorithm is denoted~$\Pcal$.

\begin{lemma}\label{lem:iswspd}
The output $\Pcal$ of our static initialisation is a $(1/\eps)$-WSPD of $\grid$.
\end{lemma}
\begin{proof}
Fix two distinct vertices $x,y$ in the same connected component of $\grid$.
Let $P,Q$ be their pieces of a tree $T$ in $\forest$. These pieces are unique because the pieces partition the vertices.
If $P\neq Q$, the top-level call covering $x,y$ is $\cross(P,Q)$; if $P=Q$, it is $\cross(P,P)$.

We follow this call until it outputs a pair covering $x,y$.
Suppose a call $\cross(C,D)$ recurses and has $x$ in one set and $y$ in the other. We may assume $x \in C$ and $y \in D$. 
By Lemma~\ref{lem:hier}, the children of each cluster partition that
cluster. Hence there is a unique child $A$ of $C$ containing $x$ and a
unique child $B$ of $D$ containing $y$.
If $A=B$, then $C=D$, and the equal-input case invokes
$\cross(A,A)$. If $A\neq B$, the recursion invokes $\cross(A,B)$. Thus there is a unique recursive call $\cross(A,B)$ with $x$ in one set and $y$ in the other. 

If a call $\cross(C,D)$ with $x\in C$ and $y\in D$ does not recurse
at a level $j>0$, then it outputs a pair of clusters that passed the
separation test, and that pair is thus \WS.
If it recurses, the level $j$ of its inputs decreases.
Since $x\neq y$, at level zero its inputs are distinct singletons, and
it outputs the pair $(\{x\},\{y\})$.
Thus there is exactly one \WS unordered output pair $(C,D)$ for which $x\in C$ and
$y\in D$.
\end{proof}

\subsection{Updating the WSPD}\label{sec:updates}

Our update strategy is as follows.
At all times, we maintain a spanning forest $\forest$, a piece partition
of $\forest$, and a hierarchy $\Hc(P)$ for each piece $P$.
Our algorithm then maintains $\Pcal$: the output that our static algorithm would
produce if rerun on this input.
Consider a top-level call $\cross(P,Q)$ on pieces of a tree.
If, after an update, both pieces are unchanged and still belong to the
same tree, then the output of $\cross(P,Q)$ is unchanged.
Thus, we only need to consider pieces that are replaced or pieces that
start or cease to belong to the same tree.

\begin{observation}\label{obs:replaced-pieces}
An update replaces at most five pieces totalling at most $20\lceil\sqrt N\rceil$ vertices.
\end{observation}

\subparagraph{Our formal update algorithm.}
After an edge update to $\grid$, we define the \emph{affected set} $S$.
This set consists of all vertices whose pieces are replaced during the
update, and, if the update is \casejoin or \casecut, it includes all vertices in
the smaller of the two trees involved in that operation.
By Observation~\ref{obs:replaced-pieces}, at most five pieces are replaced.
Consider running the static algorithm before and after the update, and distinguish their top-level calls as the \emph{old top-level calls} and the \emph{new top-level calls}.
Each top-level call has as input two sets of vertices $P$ and~$Q$, each either
contained in $S$ or disjoint from $S$.
We delete all WSPD pairs produced by an old top-level call
$\cross(P,Q)$ for which at least one of $P$ and $Q$ is contained in
$S$, unless $P$ and $Q$ are both unchanged pieces of the smaller tree.
After constructing the new piece partition and hierarchies for every
current piece $P\subseteq S$, invoke $\cross(P,Q)$ for every current
piece $Q$ in the same tree, including $Q=P$, unless $P$ and $Q$ are both unchanged pieces of the smaller tree.
If both $P$ and $Q$ are contained in $S$, invoke this call only once.

\begin{lemma}\label{lem:update-wspd}
Our edge-update algorithm restores $\Pcal$, the piece
partition, and the hierarchies.
\end{lemma}
\begin{proof}
Our algorithm deletes the outputs of all old top-level calls with
an input piece contained in $S$ and computes the outputs of all new
top-level calls with an input piece contained in~$S$. In both cases,
the exception is a call whose inputs are both unchanged pieces of
the smaller tree.
Two such pieces belong to a common tree both before and after the
update, so their call is both an old and a new top-level call.
Their hierarchies are unchanged, so the call has the same output.
The hierarchies of pieces disjoint from $S$ are also unchanged.
It remains to check that the static algorithm makes the same
top-level calls on these pieces before and after the update.
In \caseadd and \caseremove, the connected components stay the same.
In \casejoin and \casecut, if two unchanged pieces start or cease
to belong to the same tree, they lie on opposite sides of the join
or cut. One of them then lies in the smaller tree and is therefore
contained in $S$.
Thus two pieces disjoint from $S$ belong to the same tree before
the update exactly when they do afterwards, so the update algorithm
can leave their calls untouched.
The retained and newly computed pairs therefore give the updated
$\Pcal$.
\end{proof}

In \caseadd the forest stays the same, so $S=\emptyset$.
The remaining cases invoke at most two forest operations (\link and \unlink) in total,
each repartitioning $O(\sqrt N)$ vertices. Hence a \caseremove has
$|S| \in O(\sqrt N)$. In \casejoin and \casecut, $S$ also includes the
$m$ vertices of the smaller tree, so $|S| \in O(m+\sqrt N)$. It remains to bound the running time in terms of $|S|$.

\subsection{Bounding the  number of recursive calls}\label{sec:callbound}

Consider all old top-level calls $\cross(P,Q)$ on two pieces of a tree
(Section~\ref{sec:static_construct}) with
$P\subseteq S$ or $Q\subseteq S$. These calls produced all pairs that we
need to delete. So, counting the top-level calls and all their
recursive calls upper bounds the number of pairs to delete.
Similarly, consider all new top-level calls with
$P\subseteq S$ or $Q\subseteq S$. The update algorithm executes these calls, apart from those on two unchanged pieces of the smaller tree, to compute
the new pairs. We next bound the total number of recursive calls and their running time.

\begin{lemma}\label{lem:piecepairs}
Fix an input consisting of a forest $F$ and a piece partition of $F$ including its hierarchies, and let $S$ be a union of
pieces in the partition. Suppose we are given the list of all top-level
calls $\cross(P,Q)$ with $P\subseteq S$ or $Q\subseteq S$. When calling $\cross$ for each call in this list, the total number of calls to $\cross$ and the time
spent executing them are both $O(\eps^{-2}|S|\log N)$. The
output consists of exactly the pairs of $\Pcal$ with a bag
contained in~$S$.
\end{lemma}

\begin{proof}
The static algorithm obtains $\Pcal$ by running all top-level calls.
Each pair produced by $\cross(P,Q)$ has one bag contained in $P$
and the other contained in $Q$. Thus every selected call produces
only pairs with a bag contained in $S$. Conversely, if a pair of
$\Pcal$ has a bag contained in $S$, then the piece containing that
bag is wholly contained in $S$, since $S$ is a union of pieces.
The top-level call that produced the pair is therefore selected.

What remains is to bound the number of calls and the time spent.
There are at most~$|S|$ top-level calls. To see this, fix a piece
$P\subseteq S$. Its possible partners are the pieces in its tree,
including $P$ itself. If $P$ is the only piece, there is just one
partner. Otherwise, every piece in the tree has at least
$\lceil\sqrt N\rceil$ vertices. The tree therefore has at most
$N/\lceil\sqrt N\rceil\le\lceil\sqrt N\rceil\le |P|$ pieces. Thus each $P\subseteq S$
has at most $|P|$ partners, and summing over them gives
the bound.

Fix a level $j<\lceil\log(4\lceil\sqrt N\rceil)\rceil$. We claim that every vertex pair covered by a call
with distinct level-$j$ clusters has Manhattan distance $O(2^j/\eps)$.
Let $\cross(A,B)$ be such a call, and let $\cross(C,D)$ be its parent
call. If $C=D$, then $A$ and $B$ lie in the same level-$(j+1)$ cluster $C$.
By \propref{it:P2} of Lemma~\ref{lem:hier}, the forest diameter of $C$ is less than $2^{j+3}$,
so every vertex of $A$ is within Manhattan distance $2^{j+3} = O(2^j/\eps)$
of every vertex of $B$.
Otherwise, the parent call failed
the separation test, so $d_1(\topof(C),\topof(D))<2^{j+4}/\eps$.
By \propref{it:P2}  of Lemma~\ref{lem:hier}, every vertex of $A$ is within Manhattan distance
$2^{j+2}$ of $\topof(C)$, and every vertex of $B$ is within the same
distance of $\topof(D)$. By the triangle inequality, the distance between any vertex pair from $A$ and $B$ is at most $2^{j+4}/\eps + 2 \cdot 2^{j+2} = O(2^j/\eps)$.

Our second claim is that both clusters contain $\Omega(2^j)$ vertices for every level-$j$ call on
distinct clusters. By \propref{it:P3} of Lemma~\ref{lem:hier},
a cluster contains at least $2^j$ vertices unless it is a whole
piece. A whole piece is the only level-$j$ cluster in its piece,
so the other cluster must lie in a different piece of the same tree.
In that case each piece of the tree contains at least
$\lceil\sqrt N\rceil$ vertices, which is $\Omega(2^j)$ since
$2^j\le 2^{\lceil\log(4\lceil\sqrt N\rceil)\rceil}<8\lceil\sqrt N\rceil$.

We next show that there are $O(\eps^{-2}|S|)$ calls at level
$j$. We count the calls that use a cluster $A\subseteq S$. A given unordered pair of clusters is used at most once.
This holds at the top level by construction. At each lower level,
only the call on the two parents can generate that pair, and it
does so at most once.
Fix a level-$j$ cluster $A\subseteq S$ and a vertex $a\in A$.
For every call $\cross(A,B)$ with $B\ne A$, the first claim puts
all of $B$ within Manhattan distance $O(2^j/\eps)$ of $a$.
These clusters $B$ on which we call $\cross(A,B)$ are disjoint, and by the second claim each
contains $\Omega(2^j)$ vertices. The ball $B_1(a,R)$ with radius $R \in O(2^j/\eps)$ that contains each such cluster $B$ contains
$O(\eps^{-2}2^{2j})$ grid vertices, so there are at most
$O(\eps^{-2}2^j)$ such calls. If there is any such call, the second
claim also gives $|A|=\Omega(2^j)$, so this bound is
$O(\eps^{-2}|A|)$. The call $\cross(A,A)$ adds at most one.
Every call at level $j$ uses at least one cluster contained in $S$,
since its top-level call has an input piece contained in $S$.
The level-$j$ clusters contained in $S$ partition $S$, so summing
over them gives $O(\eps^{-2}|S|)$ calls at level $j$.

There are at most $|S|$ top-level calls and $O(\eps^{-2}|S|)$ calls
at each of the $\lceil\log(4\lceil\sqrt N\rceil)\rceil$ levels below
the top level. Thus, there are $O(\eps^{-2}|S|\log N)$ calls in total.
Each invocation of $\cross$ takes constant time
plus constant time per recursive call it generates.
\end{proof}

\subsection{Implementing our high-level algorithm}\label{sec:implementation}

Each cluster in a piece hierarchy stores a list of its vertices.
The WSPD is a collection of pairs $(A,B)$, where $A$ and $B$ point
to clusters. For each top-level call $\cross(P,Q)$, we store its output pairs
in one list. We also store for each tree $T$ in $\forest$ its \emph{piece tree}, which is obtained by contracting each piece of $T$ into a single node and then connecting two nodes if and only if their pieces are connected by an edge in $T$. A traversal of the piece tree lists the pieces of $T$ in time linear in their number. Each piece $P$ also stores
its top-level calls $\cross(P,Q)$ in a balanced search tree keyed by $Q$.
It remains to find the old and new top-level calls with at least one
input piece contained in $S$, to delete the old pairs
and compute the new ones.

\begin{lemma}\label{lem:rebuilding}
Our update algorithm takes $O(\eps^{-2}|S|\log N)$ worst-case time
per update, in addition to the time for maintaining the forest,
piece partition and hierarchies.
\end{lemma}

\begin{proof}
First, we establish $S$. 
Right before our update algorithm replaces an original piece, we add its vertices to $S$. 
If the update is \casejoin or \casecut, we use, before \link{}$(uv)$ or after \unlink{}$(uv)$, a simultaneous depth-first search starting from $u$ and $v$ in the relevant trees containing them. The first search to finish gives the smaller tree.
If it has $m$ vertices, this takes $O(m)$ time by the degree bound, and we add all its vertices to $S$ in $O(m)$ time.

Whilst building $S$, we also find and delete the old top-level calls
$\cross(P,Q)$ with $P\subseteq S$ or $Q\subseteq S$, except those on two unchanged pieces of the smaller tree. Deleting a call removes its entry at each input piece and deletes
its output list. Just before replacing an original piece, we delete all old
calls that use it. After updating the partition, we also traverse the smaller tree and mark its unchanged pieces.
At each of them, we delete the old calls still listed whose other input piece is not marked, as that piece lies in the other tree.
The traversal of the smaller tree takes $O(m)$ time. By the
top-level count in the proof of Lemma~\ref{lem:piecepairs}, we
delete at most $|S|$ calls, spending $O(|S|\log N)$ time on their
search-tree entries to identify them. We spend constant time per output pair deleted,
so Lemma~\ref{lem:piecepairs} gives a total time of
$O(\eps^{-2}|S|\log N)$ to find and delete the old calls and their
output pairs.

We then execute all new top-level calls $\cross(P,Q)$ with
$P\subseteq S$ or $Q\subseteq S$, except those on two unchanged pieces of the smaller tree. We collect the pieces created
during the update, together with
the unchanged pieces of the smaller tree when performing \casejoin or \casecut.
These 
are exactly the pieces contained in $S$.
We update the piece tree of each tree in $O(|S|)$ time once we have identified all old and new pieces: we delete the nodes of the replaced pieces, add a node for each new piece, and connect it to the nodes of the pieces at the other ends of its outgoing edges in~$F$, at most four per vertex, adding an edge between two new nodes only once. Note that when \unlink{}$(uv)$ splits a tree, this corresponds to splitting its piece tree into two by removing an edge, if $uv$ joins two pieces, and otherwise by these node replacements.
For each piece $P$ contained in $S$, we traverse the piece tree to loop over all pieces $Q$ in the same
tree, including $P$ itself. If $P$ and $Q$ are both marked, we skip~$Q$, as their call is already stored. If $Q\subseteq S$, we issue the call
only when the identifier of $P$ is at most that of $Q$, so each
call is issued once. A tree with at least two pieces has
$O(\sqrt N)$ pieces of size at least $\lceil\sqrt N\rceil$
vertices, so the loop for $P$ takes $O(|P|)$ iterations. A
one-piece tree gives just one iteration. Summing over the pieces
in $S$ gives $O(|S|)$ iterations. Executing the calls and updating the search trees then takes
$O(\eps^{-2}|S|\log N)$ time by Lemma~\ref{lem:piecepairs}.
\end{proof}

\begin{restatable}{theorem}{mainthmbody}\label{thm:main}
On a grid graph $\grid$ under edge insertions and deletions, we can maintain an explicit
$(1/\eps)$-WSPD of size $O(\eps^{-2}N\log N)$ using $O(\eps^{-2}N\log N)$ total space, where $N$ is the number of vertices.
Each vertex belongs to $O(\log N)$ distinct bags, and every bag is connected.
Initialisation takes $O(\eps^{-2}N\log N+N\log^2 N)$ time.
The amortised edge-update times are:
\begin{enumerate}[(i)]
 \item\label{it:insert-between} Inserting an edge between components of sizes $n\ge m$: $O(\eps^{-2}(\sqrt N+m)\log N)$.
 \item\label{it:insert-within} Inserting an edge within a component: $O(\log^2 N)$.
 \item\label{it:delete-split} Deleting an edge that splits a component into sizes $n\ge m$: $O(\eps^{-2}(\sqrt N+m)\log N)$.
 \item\label{it:delete-connected} Deleting an edge while its component stays connected: $O(\eps^{-2}\sqrt N\log N)$.
\end{enumerate}
\end{restatable}

\begin{proof}
Lemmas~\ref{lem:iswspd} and~\ref{lem:update-wspd} imply that our update procedure maintains a $(1/\eps)$-WSPD.
By definition of a piece partition (Definition~\ref{def:piecepartition}) and Lemma~\ref{lem:hier}, the bags are connected and each
vertex belongs to $O(\log N)$ distinct bags. 
For our initial construction, we can invoke  Lemma~\ref{lem:piecepairs} where $S$ is the set of all vertices in $\grid$. This yields 
$O(\eps^{-2}N\log N)$ output pairs in $O(\eps^{-2}N\log N)$ time, after the
$O(N\log^2 N)$-time initialisation of Lemma~\ref{lem:piece-maintenance}.

In addition to the $O(\log^2 N)$ amortised work to update the data structure of~\cite{HolmLT01}, each update to $\grid$ takes the
time of Lemma~\ref{lem:piece-maintenance} plus
$O(\eps^{-2}|S|\log N)$ worst-case time by Lemma~\ref{lem:rebuilding}.
Substituting the bounds on $|S|$ from Section~\ref{sec:updates}
gives the stated update times.
\end{proof}

\section{Running times adaptive to the connected component sizes}\label{app:adaptive}

In this section, we improve the update times of Theorem~\ref{thm:main}
by basing the piece size on the size of each connected component.
As a consequence, our running times no longer depend polynomially on the number of vertices $N$ but on the sizes of the involved connected components.
Furthermore, we allow for vertex insertions and deletions in the grid graph. 
Finally, we also improve our running time dependency on $\eps$.

\adaptivethm*

In Theorem~\ref{thm:adaptive}, item (i) covers the cases \casejoin and \casecut, item (ii) the case \caseremove, and item (iii) the case \caseadd as defined in Section~\ref{sec:overview}.

\subparagraph{Adapting the piece partition.} Fix a tree $T$ of the spanning forest $\forest$ and let $n$ be the number of vertices of $T$. We store for each $T$ an integer $K \in O(n)$. We alter the definition of a piece partition (Definition~\ref{def:piecepartition}): each piece has between $K$ and $4K$ vertices, unless the tree
has fewer than $K$ vertices, in which case it forms one piece. 
Initially, we set $K := \lceil\eps\sqrt{n/\log n}\rceil$. 

\subparagraph{Static initialisation.} For every tree $T$ in $\forest$, construct its piece partition using $K$ in place of
$\lceil\sqrt N\rceil$ in Definition~\ref{def:piecepartition}. When $K=1$, we use singleton pieces.
Each piece then contains between $K$ and $4K$ vertices. We then construct a hierarchy for each piece, and extend every hierarchy to level $\lceil\log(4\lceil\sqrt N\rceil)\rceil$. As before, for each level that is added when extending the hierarchy there is only a single cluster that is equal to the piece and whose only
child is the single cluster at the preceding level. We store the additional levels implicitly. In a top-level call $\cross(P,Q)$ (recall that a top-level call is a call between the top clusters of two pieces), we immediately descend to level $\lceil\log\max\{|P|,|Q|\}\rceil$, which does not change the output pairs.
We then run the original static algorithm (Section~\ref{sec:static_construct}): call $\cross(P,Q)$ for every
unordered pair of pieces in the same tree, including $P=Q$. We also construct all auxiliary structures as discussed in Section~\ref{sec:implementation}.

\subparagraph{Updating the pieces for edge updates.}
We maintain the piece partitions so that every tree continues to use
one common value of $K$. In \casejoin and \casecut, we rebuild the
pieces of the smaller tree. The larger tree keeps its choice of $K$
unless its size has changed enough to require a full rebuild.

For each tree, we store a reference size $s$ and set
$K=\lceil\eps\sqrt{s/\log s}\rceil$.
Initially, $s=n$.
We keep $s$ and $K$ while the current size of the tree lies in $[s/2,2s]$.

For a \casejoin or \casecut, let $T_1$ and $T_2$ be the two trees
joined by the insertion or produced by the deletion, with
$|T_1|\ge|T_2|=m$.
Lemma~\ref{lem:rebuilding} finds $T_2$
and its size $m$ in $O(m)$ time.

In \casejoin, the merged tree inherits $s$ and $K$ from $T_1$.
The pieces of $T_1$ already use this value of $K$, but the pieces
of $T_2$ may use a different one.
We repartition $T_2$ using the value~$K$ from $T_1$, then apply
\link to the inserted edge.
The \link operation repairs the pieces,
as in Section~\ref{sec:piece-maintenance}.
The resulting partition uses the same value of $K$ throughout the
merged tree.

In \casecut, first apply \unlink using the old value of $K$.
This repairs any piece split by the deleted edge and gives valid
piece partitions of both resulting trees.
For the smaller tree $T_2$, set $s=m$ and $K := \lceil\eps\sqrt{s/\log s}\rceil$,
and replace its entire piece partition.
The larger tree $T_1$ keeps $s$ and $K$.

After a \casejoin or \casecut, check the size of the tree that inherited $s$, that is, the merged tree in \casejoin and $T_1$ in \casecut.
If its size lies outside $[s/2,2s]$, set $s$ to its current size,
recompute $K$, and rebuild all its pieces.
The smaller tree produced by a cut already has $s=m$, so it needs
no further rebuild.

The remaining update cases keep their component sizes and hence
their values of $s$ and~$K$.
An \caseadd leaves the forest and its pieces unchanged.
A \caseremove applies \unlink and \link if the deleted edge is
replaced in the spanning forest; otherwise, the pieces remain unchanged.
When $K=1$, every piece is a singleton, so no piece repairs are required.
For every replacement piece, construct its hierarchy and extend it
to level $\lceil\log(4\lceil \sqrt{N} \rceil)\rceil$.

\subparagraph{Updating the WSPD pairs for edge updates.}
After each edge update, we restore the WSPD that the static algorithm would produce on the
updated piece partitions and hierarchies.
Let $S$ be the union of the pieces from before the update
that we replace during the update. Note that every old piece that contains a vertex of the smaller tree is replaced in
\casejoin and \casecut, so $S$ contains that entire smaller tree.
Each repartition preserves its vertex set, so the final
replacement pieces also partition~$S$.
Only top-level calls with an input piece contained in $S$ need updating.
Pieces outside $S$ keep their hierarchies.

Any two pieces brought together by a \casejoin or separated by a \casecut
therefore have at least one piece in $S$.
Thus two pieces outside $S$ belong to the same tree after the update
exactly when they did before, and their top-level call remains unchanged.
The proof of Lemma~\ref{lem:update-wspd} therefore shows that deleting
the old top-level calls with an input piece in $S$ and computing
the new ones restores the output of the static $(1/\eps)$-WSPD construction algorithm.

\subparagraph{Vertex updates (doubling trick).}
So far, $N$ stayed fixed. To insert and delete vertices, we use a doubling trick~\cite{Overmars83}.
A grid vertex has at most four incident edges. A vertex is always added as an isolated vertex. We delete a vertex only after deleting its at most four incident edges as edge deletions. So at most four edge deletions precede a vertex deletion, and the vertex itself is isolated when it is inserted or deleted.
We keep an integer $\hat N$ with $\hat N/4\le N\le\hat N$, and the structure of~\cite{HolmLT01} has $\hat N$ vertex slots, of which $N$ hold the vertices of $\grid$.
The free slots are isolated, and we store no piece for them.
Inserting a vertex $v$ assigns it a free slot and creates the singleton piece $\{v\}$ with its hierarchy; the top-level call $\cross(\{v\},\{v\})$ produces no pairs.
Deleting $v$ removes its piece and frees its slot.

When $N$ exceeds $\hat N$ or $\max\{1,N\}$ falls below $\hat N/4$, we set $\hat N=\max\{2,2N\}$ and rebuild only the structure of~\cite{HolmLT01}, on $\hat N$ slots, such that it still stores the same forest $F$ as follows. We first insert the edges of $F$ in the structure of~\cite{HolmLT01}, and then insert the remaining edges in $G$. As \caseadd does not trigger any \link or \unlink, this does not change the forest $F$. Since the additional hierarchy levels are implicit, the pieces, explicitly stored hierarchy nodes and WSPD pairs remain unchanged.

\begin{proof}[Proof of Theorem~\ref{thm:adaptive}]
We prove the bounds stated in Theorem~\ref{thm:adaptive}. We first discuss the running time of the static initialisation, which also implies a bound on the WSPD size, and then discuss the update times. We assume $N$ to be fixed; at the end we discuss how vertex updates can be incorporated in the stated bounds.

\subparagraph{Static initialisation and WSPD size.}
As all piece hierarchies are still extended to the common level $\lceil\log(4\lceil\sqrt N\rceil)\rceil$, as in Section~\ref{sec:pieces}, Lemma~\ref{lem:iswspd} 
applies with the same proof and shows that the output of the static initialisation is a WSPD.

We next bound the running time of the initialisation. We first show that for a tree with $n$ vertices, finding and executing all top-level calls with a fixed input piece $P$ takes $O(1+n/K+\eps^{-2}|P|\log n)$ time.

The top-level calls contribute $O(1+n/K)$ work for each piece.
Indeed, fix a piece $P$. There is one top-level call involving $P$
for every piece $Q$ in its tree, including $Q=P$.
Since each piece has at least $K$ vertices, the tree has at most
$n/K$ pieces. 

Below the top level, we bound all recursive calls generated by these
calls involving $P$. Recall that we skip the levels between $\lceil\log(4K)\rceil$ and $\lceil\log(4\lceil\sqrt N\rceil)\rceil$, where each call would compare the same clusters. For the lower levels, excluding the initial call for each pair of pieces, the counting argument of
Lemma~\ref{lem:piecepairs}, with $S=P$, gives
$O(\eps^{-2}|P|)$ calls per level.
To reuse that argument, we must check that each of the clusters $C\neq D$ of a call
$\cross(C,D)$ at level
$j<\lceil\log(4 K)\rceil$ contains $\Omega(2^j)$ vertices.

For a cluster $C$ that is not equal to its piece, \propref{it:P3} of Lemma~\ref{lem:hier}
states that $C$ has at least $2^j$ vertices.
For a cluster $C$ that is equal to its piece, its distinct partner $D$ belongs to
another piece, as $C$ is the only cluster for its piece at this level. The cluster $C$ has at least $K$ vertices, and $j<\lceil\log(4K)\rceil$ implies $2^j<8K$. Thus $C$ also contains $\Omega(2^j)$ vertices, as required.

There are $\lceil\log(4K)\rceil=O(\log n)$ such levels, so the calls below the top-level calls contribute
$O(\eps^{-2}|P|\log n)$ work.
Together with the top-level calls, this proves the claimed bound
$O(1 +n /K+\eps^{-2}|P|\log n)$. As $K = \lceil\eps\sqrt{n/\log n}\rceil$, there are at most $n/K$ top-level calls that include $P$, where $n/K \in O(\eps^{-2} K \log n) \subseteq O(\eps^{-2}|P|\log n)$.

Building the hierarchy for the piece $P$ takes $O(|P|\log n)$ time and space by
Lemma~\ref{lem:piece-hierarchy} (recall that the additional levels that go up to $\lceil \log(4\lceil \sqrt{N} \rceil)\rceil$ are implicit). Recall that additionally we store the top-level calls for each piece in a balanced search tree. Constructing these trees incurs $O(\log N)$ additional time for each top-level call. 
As $K = \lceil\eps\sqrt{n/\log n}\rceil$, 
summing over all pieces and trees gives a construction time of $O(\eps^{-2}N \log^2 N)$, including the $O(N \log^2N)$ time to construct the forest data structure of~\cite{HolmLT01}.

From the number of recursive calls, we obtain a WSPD of size $O(\eps^{-2}N\log N)$. The search trees store a constant number of entries per top-level call, and the hierarchies and connectivity structure use $O(N\log N)$ space, so the total space usage is $O(\varepsilon^{-2}N\log N)$.

\subparagraph{Update time for edge updates.}
Once the set $S$ is established, use the implementation from the proof of
Lemma~\ref{lem:rebuilding} unchanged.
Each insertion or deletion of a top-level call incurs $O(\log N)$
time to update the search trees that store the calls.
The preceding call bounds therefore give
$O(1+\eps^{-2}|S|\log n\log N)$ time to update the WSPD.
Finding the smaller tree takes $O(m)$ time, and constructing the
replacement piece partitions and hierarchies takes
$O(|S|\log n)$ time.

We first bound $|S|$ for updates that do not trigger a full rebuild.
In \casejoin and \casecut,~$S$ contains the $m$ vertices of the smaller
tree and $O(K)$ further vertices, where $K$ is the piece size retained
by the larger tree. Indeed, \link and \unlink replace only $O(1)$
pieces on the larger side.
In \caseremove, Observation~\ref{obs:replaced-pieces} gives
$|S|=O(K)$.
Thus the update takes
$O(\eps^{-2}(m+K)\log n\log N)$ time,
with $m=0$ in \caseremove.

Substituting the choice of $K$ bounds the cost of these local repairs.
For the tree of size $n$ retaining~$s$, we have $s=\Theta(n)$:
its size before the update lies in $[s/2,2s]$, and a cut keeps at
least half its vertices in the larger tree.
If $K\ge2$, then
$K=O(\eps\sqrt{n/\log n})$, so
$\eps^{-2}K\log n\log N
=O(\eps^{-1}\sqrt{n\log n}\log N)$.
If $K=1$, a \casejoin or \casecut has $m\ge1$, so the term for $K$ is absorbed
by the term for $m$. A \caseremove with $K=1$ keeps all singleton
pieces and pairs, so it takes constant time apart from the
connectivity structure.

Full rebuilds are paid for by the size changes since $s$ was set.
Each \casejoin or \casecut that passes this value of $s$ to the larger tree
adds or removes $m$ vertices.
Including the update that triggers the rebuild, leaving $[s/2,2s]$
therefore requires $\sum m\ge s/2$.
The tree still has $\Theta(s)$ vertices when rebuilt, as
a \casejoin at most doubles its previous size, and a \casecut keeps the
larger half.
Rebuilding its pieces, hierarchies, and WSPD takes
$O(\eps^{-2}s\log^2 s)$ time: its hierarchies have $O(\log s)$ levels that we store explicitly, and the search tree of each of its pieces $P$ stores the calls $\cross(P,Q)$ keyed by the pieces $Q$ of the same tree (Section~\ref{sec:implementation}), so it has $O(s)$ keys and each operation takes $O(\log s)$ time.

We charge this rebuild to those preceding size changes.
Charging $O(\eps^{-2}m\log^2 s)$ to each \casejoin or \casecut provides
enough total time, since $\sum m\ge s/2$.
Throughout these updates, $n=\Theta(s)$, so this adds
$O(\eps^{-2}m\log n\log N)$ amortised time per \casejoin or \casecut, as $n\le N$ at each of them.
Each update is charged only for the value of $s$ inherited by its
larger tree.

Adding the $O(\log^2N)$ amortised connectivity cost, a \casejoin
or \casecut takes
$O((\eps^{-1}\sqrt{n\log n}+\eps^{-2}m\log n)\log N+\log^2N)$
amortised time.
A \caseremove takes
$O(\eps^{-1}\sqrt{n\log n}\log N+\log^2N)$ amortised time.
An \caseadd changes no pieces or pairs and takes $O(\log^2N)$
amortised time.

\subparagraph{Update time for vertex updates.}Inserting or deleting an isolated vertex takes constant time, as its piece, explicitly stored hierarchy and search tree have constant size.
In a rebuild, only the data structure of~\cite{HolmLT01} is reconstructed.
Let $\hat{N}_\text{old}$ and $\hat{N}_\text{new}$ denote the $\hat{N}$
values before and after the rebuild.
As there are $O(N)$ edges at the time of the rebuild, it takes
$O(\hat N_\text{new}\log^2\hat N_\text{new})$ time.
Since $N=\hat N_\text{old}/2$ immediately after the previous rebuild,
at least $\hat N_\text{old}/4$ vertex updates precede the current rebuild.
As $\hat N_\text{new}\in\Theta(\hat N_\text{old})$, charging the rebuild
to these updates gives $O(\log^2\hat N_\text{old})$ amortised time per
vertex update.
Edge updates do not change $N$ and are charged nothing.
Since $\hat N/4\le\max\{1,N\}\le\hat N$, the bounds in $\hat N$ are the stated
bounds in $N$.
\end{proof}

\section{Lower bounds}
\label{app:wspd-update-lower-bounds}

We show lower bounds for the \casejoin, \casecut and \caseremove operations. 
We now distinguish three kinds of pairs.
The pairs $(A,B)$ of the WSPD, which we have so far called pairs, are from now on called \emph{bag pairs}.
In the representation of Section~\ref{sec:prelim}, a bag pair is stored as a \emph{pointer pair} $(p,q)$, where $p$ and $q$ point into the list $W$ of stored bags, so that $A$ and $B$ are in reality pointers.
A pair $(a,b)$ with $a\in A$ and $b\in B$ is a \emph{point pair}. Recall that a bag pair $(A, B)$ of the WSPD \emph{covers} a point pair $(a, b)$ if $a \in A$ and $b \in B$. 

\subparagraph*{From pair counts to update time.}
Our lower bounds count the bag pairs that an update
must add, remove, or change. They thereby lower-bound the update time
of algorithms that process each affected bag pair individually.
Our grid-graph algorithm falls in that category.

However, a lower bound on the number of pairs that need to change does not imply a lower bound on the running time needed by an algorithm, at least not in the way we define the $(1/\eps)$-WSPD. 
Indeed, in our representation, several
pointer pairs may share a stored bag. If the bag can be edited in
place, one edit can change several bag pairs at once. In particular,
a single edit to a bag shared by $\Theta(N)$ pointer pairs can change
$\Theta(N)$ bag pairs.
Thus, the lower bound on the number of pairs that change only gives a lower bound on running time if the algorithm processes those pairs individually.

One way to enforce such a lower bound is to require the algorithm to report which bag pairs
were added, removed, or changed.
Our grid-graph algorithm can support this extra feature without
incurring any asymptotic overhead.

\subsection{A lower bound for \casejoin and \casecut}

\begin{theorem}\label{thm:wspd-join-lower}
For sufficiently large $n$ and $1 \leq m \leq n$, and $0<\eps <\frac{1}{4}$, there is a
grid graph $\grid$ with two connected components of sizes $n$ and $m$ such that
inserting an edge between them forces the addition of
$\Omega(\min\{nm,\eps^{-1}\sqrt n+\eps^{-2}m\})$ bag pairs to the $(1/\eps)$-WSPD.
Removing this edge requires $\Omega(\min\{nm,\eps^{-1}\sqrt n+\eps^{-2}m\})$ bag pairs to be removed from the $(1/\eps)$-WSPD.
\end{theorem}

\begin{figure}
    \centering
    \includegraphics{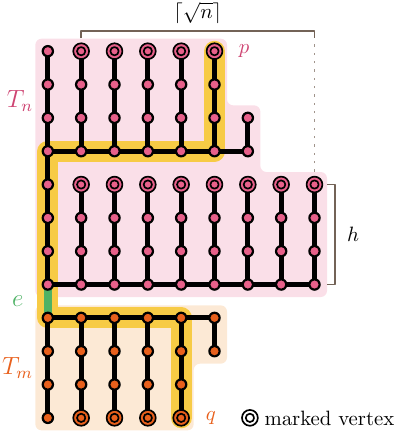}
    \caption{The trees $T_n$ (pink) and $T_m$ (orange) for $\lceil\sqrt n\rceil=8$, $h=4$, $n=62$ and $m=22$, with their marked vertices drawn large. $T_n$ is a full comb with a partially completed comb stacked above it, and $T_m$ is a single partially completed comb; the brackets mark the $\lceil\sqrt n\rceil$ teeth of a comb and a tooth of $h$ vertices. The \casejoin inserts $e$ (green) between the two roots.
    The path from the marked vertex $p\in T_n$ to the marked vertex $q\in T_m$ (yellow) runs through both spines and has length~$20$. In general, marked $p\in T_n$ and $q\in T_m$ are at distance at most $6\lceil\sqrt n\rceil+1$, so both bags of a pair covering $(p,q)$ have diameter less than~$h$.
    }
    \label{fig:trees}
\end{figure}

\begin{proof}
Let $h=1+\lceil 8\eps\lceil\sqrt n\rceil\rceil$. For each $s\in\{n,m\}$, build a tree $T_s$ on the grid as follows, stopping as soon as it has $s$ vertices (see Figure~\ref{fig:trees}).
To build $T_n$, start at $(0,0)$ and grow a vertical path to
$(0,h-1)$. For $x=1,\ldots,\lceil\sqrt n\rceil$, add the edge from $(x-1,0)$ to $(x,0)$
and grow a tooth from $(x,0)$ to $(x,h-1)$. A full comb has $\lceil\sqrt n\rceil$ teeth
and $(\lceil\sqrt n\rceil+1)h=\Theta(\sqrt n+\eps n)$ vertices. Stack successive combs
above it, joining each to the one below by an edge in column zero.
Stop as soon as $T_n$ has $n$ vertices (this may add a partially completed comb at the top). To build $T_m$, start at
$(0,-1)$ and follow the same construction downwards, stopping after
$m$ vertices. In each tree, mark the tip of every completed tooth,
or the root if no tooth is complete.
We say the \emph{root} of $T_n$ is $(0, 0)$ and the root of $T_m$ is $(0, -1)$.
In each tree, the vertical path in column zero is its \emph{spine}, which ends at the root.

\subparagraph*{Number of marked vertices and distance to the root.}
The trees $T_n$ and $T_m$ have $\Theta(1+n/h)$ and $\Theta(1+m/h)$
marked vertices, respectively. Indeed, the construction grows vertical
blocks of $h$ vertices one after another, and only the last block can be
incomplete. Every complete
block of $h$ vertices forms a marked tooth, except for the first block
of each comb, which lies on the spine. As a comb has
$\lceil\sqrt n\rceil\ge1$ teeth, no two consecutive blocks lie on the
spine, so at least $\lfloor s/(2h)\rfloor$ of the $\lfloor s/h\rfloor$
complete blocks of $T_s$ are marked teeth.
Counting the root when no tooth is complete, $T_s$ thus has between $\max\{1,\lfloor s/(2h)\rfloor\}$ and $\max\{1,\lfloor s/h\rfloor\}$ marked vertices, which is $\Theta(1+s/h)$.
Every marked vertex lies within $3\lceil\sqrt n\rceil$ steps of the root of its tree, as each full comb uses $(\lceil\sqrt n\rceil+1)h$ vertices, so the vertical distance to
the root is at most $n/(\lceil\sqrt n\rceil+1)+h$ in $T_n$ and $m/(\lceil\sqrt n\rceil+1)+h$ in $T_m$.
Both are upper bounded by $\lceil\sqrt n\rceil+h$. The path to the root is monotone in
both coordinates and uses at most $\lceil\sqrt n\rceil$ horizontal edges, so its length
is at most $2\lceil\sqrt n\rceil+h$, which is at most $3\lceil\sqrt n\rceil$ if $h\le\lceil\sqrt n\rceil$.
If $h>\lceil\sqrt n\rceil$, a full comb would need $(\lceil\sqrt n\rceil+1)h>n$ vertices, so each tree is a single partial comb.
Then the path has at most $h-1\le 2\lceil\sqrt n\rceil$ vertical edges, as $\eps<1/4$, and fewer than $n/h<\lceil\sqrt n\rceil$ horizontal edges.

\subparagraph*{Counting bag pairs after an update.}
Consider first the graph before we insert the edge $e$ between the two
roots. Since $T_n$ and $T_m$ are distinct connected components, no
bag pair $(A,B)$ of the $(1/\eps)$-WSPD may cover a vertex pair
$p\in T_n$, $q\in T_m$.
When inserting the edge between the roots (a \casejoin), each pair of marked vertices from different
trees requires a distinct bag pair. Indeed, let $p\in T_n$ and $q\in T_m$ be marked. Their distance after
the insertion is at most $3\lceil\sqrt n\rceil+1+3\lceil\sqrt n\rceil=6\lceil\sqrt n\rceil+1$. Hence for any bag pair $(A, B)$ covering $(p,q)$, the diameters of $A$ and $B$ are at most $\eps(6\lceil\sqrt n\rceil+1)<h$.
Any two distinct marked vertices are at distance at least $h$.
Thus each bag pair $(A, B)$ covering $(p,q)$ has both $A$ and $B$ containing
only one marked vertex, namely $p$ and $q$, respectively.
So $(A,B)$ covers no other pair of marked vertices.

\subparagraph*{The lower bound.}
The \casejoin therefore adds at least
$\Omega((1+n/h)(1+m/h))$ bag pairs. If $\sqrt n\ge1/\eps$, then
$h=\Theta(\eps\sqrt n)$ and this gives
$\Omega(\eps^{-1}\sqrt n+\eps^{-2}m)$ bag pairs. Otherwise,
$h=O(1)$ and this gives $\Omega(nm)$ bag pairs.
In both cases, this is $\Omega(\min\{nm,\eps^{-1}\sqrt n+\eps^{-2}m\})$. Similarly, consider removing the inserted edge (a \casecut operation): all bag pairs covering a pair of marked vertices from different subgraphs must be removed from the $(1/\eps)$-WSPD, since the marked vertices in $T_n$ are no longer connected to the marked vertices in $T_m$.
\end{proof}

\subsection{A lower bound for \caseremove}

\begin{theorem}\label{thm:wspd-remove-lower}
Suppose $0<\eps<1/20$ and $\eps\sqrt n\to\infty$ as $n\to\infty$. There is a
connected $n$-vertex grid graph $G$ such that, for every
$(1/\eps)$-WSPD of $G$ of size $o(n^2)$, some \caseremove makes
the two bags in each of $\Omega(\eps^{-1}\sqrt n)$ distinct bag pairs
cease to be well-separated.
\end{theorem}

\begin{figure}
    \centering
    \includegraphics{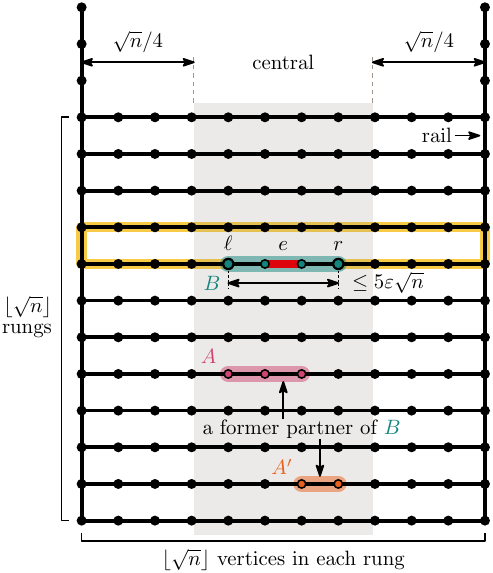}
    \caption{The graph $G$ for the $\caseremove$ lower bound for $\lfloor\sqrt n\rfloor=12$ and $n=150$.
    Deleting $e$ (a \caseremove) makes the bags $A$ and $B$ cease to be well-separated, and likewise $A'$ and $B$.
    Once $e$ is deleted, every $\ell$--$r$ path visits a rail like the yellow one.%
    }
    \label{fig:ladder-big}
\end{figure}

\begin{proof}
To construct $G$ (see Figure~\ref{fig:ladder-big}), take a subdivided ladder on a
$\lfloor\sqrt n\rfloor\times\lfloor\sqrt n\rfloor$ square grid:
the two outer columns form its rails, and each row forms a rung.
Distribute the remaining $n-\lfloor\sqrt n\rfloor^2$ vertices as
evenly as possible between two vertical paths extending upwards from
the two top corners. Each of these paths has length at most $\lfloor\sqrt n\rfloor$.
We call a vertex \emph{central}
if its horizontal distance from each outer column is at least
$\sqrt n/4$. Each rung has at least $\sqrt n/2-3$ central vertices.

\subparagraph*{Diameter.}
$G$ has diameter at
most $5\sqrt n$, and the upper bound on the diameter still holds after deleting any horizontal edge from $G$. Indeed, every vertex can reach a rail of the
ladder in at most $\sqrt n$ steps, even after the deletion of any horizontal edge. Any two vertices on the rails are at distance at most
$3\sqrt n$, since an intact row connects the two rails.

\subparagraph*{Central vertices in a bag.}
Fix a $(1/\eps)$-WSPD of $G$ of size $o(n^2)$.
Well-separation bounds the diameter of each bag by $\eps$ times the diameter of $G$,
hence by $5\eps\sqrt n<\sqrt n/4$.   A bag containing a central vertex
therefore lies in a single row, since reaching another row from a central
vertex requires visiting a rail, which takes at least $\sqrt n/4$ steps.
Thus each of the bags in the WSPD contains at most $1+\lfloor 5\eps\sqrt n\rfloor$ central
vertices.

\subparagraph*{Edges that break a bag pair.}
We lower bound, for each bag
pair, the number of horizontal edges whose deletion makes its two bags
cease to be well-separated.
Consider a bag pair $(A,B)$, and let $c_A$ and $c_B$ count the central
vertices in $A$ and $B$, respectively, with $c_A\le c_B$. If $c_B\ge2$,
let $\ell$ and $r$ be the leftmost and rightmost central vertices of $B$.
The bag $B$ lies in the row of $\ell$ and $r$, but by the definition of a WSPD (Definition~\ref{def:wspd})
it is not required to be connected, so it may skip vertices between them.
The argument below does not use these skipped vertices.
Deleting any horizontal edge $e$ between $\ell$ and $r$ in their row
forces every $\ell$ to $r$ path to visit a rail. Hence
$\diam_{G-e}(B)\ge d_{G-e}(\ell,r)\ge\sqrt n/4$. The shortest distance in $G-e$ between a vertex of $A$ and a
vertex of $B$ is at most the graph diameter, which is at most
$5\sqrt n$. Hence
$\eps d_{G-e}(A,B)\le 5\eps\sqrt n<\sqrt n/4\le\diam_{G-e}(B)$.
Thus deleting any of the at least $c_B-1$ horizontal edges between
$\ell$ and $r$ makes $A$ and $B$ cease to be well-separated.

\subparagraph*{The lower bound.}
It remains to find one edge whose deletion has this effect on many
bag pairs. There are $\Theta(n^2)$ point pairs of central vertices to
cover. A WSPD of size $o(n^2)$ is too small to cover the
central vertex pairs one at a time, as bag pairs with $c_B\le1$ do,
so for large~$n$ bag pairs with $c_B\ge2$ cover at least half of the central vertex pairs. Each such bag pair covers $c_A \cdot c_B$ central vertex
pairs, of which there are $\Omega(n^2)$ in total, so $\sum c_Ac_B=\Omega(n^2)$ over these bag pairs. Since
$c_A=O(\eps\sqrt n)$, it follows that
$\sum c_B=\Omega(n^2/(\eps\sqrt n))$. Each such bag pair ceases to be
well-separated under at least $c_B-1\ge c_B/2$ edge deletions.
Call a horizontal edge $e$ and a bag pair $(A,B)$ \emph{incident} if
deleting $e$ makes $A$ and $B$ cease to be well-separated.
In total there are thus at least $\sum c_B/2=\Omega(n^2/(\eps\sqrt n))$ incidences.
Averaging over the horizontal edges, of which there are fewer than $n$, provides an edge
whose deletion makes $\Omega(\eps^{-1}\sqrt n)$ bag pairs
cease to be well-separated.
\end{proof}

\subsection{Lower bounds for unit disk graphs}\label{sec:lower-udg}
\begin{figure}[b]
    \centering
    \includegraphics{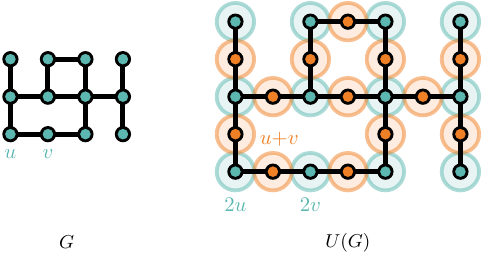}
    \caption{A grid graph $G$ and the unit disk graph $U(G)$, with a disk at $2v$ for every vertex $v$ and at $u+v$ for every edge $uv$ of $G$. $U(G)$ is $G$ with every edge subdivided once.}
    \label{fig:udg-subdivision}
\end{figure}
Both lower bounds carry over to unit disk graphs, with disk updates in place of edge updates.
A grid graph $\grid$ with every edge subdivided once, scaled by two, is a unit disk graph $U(\grid)$, with a disk of radius~$1/2$, as in Section~\ref{sec:udg}, at every vertex and at the midpoint of every edge (Figure~\ref{fig:udg-subdivision}).
Inserting or deleting an edge of $\grid$ then amounts to inserting or deleting a midpoint disk, and distances between vertices double, so keeping only the vertex disks in each bag, and dropping pairs with an empty bag, turns a $(1/\eps)$-WSPD of $U(\grid)$ into one of $\grid$.
For Theorem~\ref{thm:wspd-remove-lower}, note that putting the midpoint disks back can only increase the diameter of a bag and decrease the distance between two bags. So if deleting an edge of $\grid$ makes a pair of this $(1/\eps)$-WSPD of $\grid$ cease to be well-separated, then deleting its midpoint disk does the same to the pair of $U(\grid)$ it came from.

\newcommand{\ltwo}[1]{\lVert#1\rVert_2}
\NewDocumentCommand{\diskjoin}{}{\hyperref[thm:udg_time]{\casename{join}}\xspace}
\NewDocumentCommand{\diskadd}{}{\hyperref[thm:udg_time]{\casename{add}}\xspace}
\NewDocumentCommand{\diskcut}{}{\hyperref[thm:udg_time]{\casename{cut}}\xspace}
\NewDocumentCommand{\diskremove}{}{\hyperref[thm:udg_time]{\casename{remove}}\xspace}

\section{Unit disk graphs}\label{sec:udg}
In this section, we show how to extend our results to dynamically maintain a $(1/\eps)$-well-separated pair decomposition for unit disk graphs. 

Let $V$ be a set of disks of radius $1/2$ in the plane. Its
\emph{unit disk graph} $U$ is their intersection graph, with an edge
between any two disks that intersect. Two disks intersect when their
centres are at Euclidean distance at most one, so equivalently, $U$ is
the graph on the centres with an edge between any two centres at
distance at most one.
For disks $x$ and $y$, write $\ltwo{x-y}$ for the Euclidean distance
between their centres. Each edge $xy$ in $U$ has weight $\ltwo{x-y}$.
We use the standard definition of a $(1/\eps)$-WSPD
(Definition~\ref{def:wspd}) where we replace $d_G$ by $d_U$, the shortest-path distance
in the unit disk graph $U$. We also use Euclidean WSPDs:

\begin{definition}
A \emph{Euclidean} $(1/\eps)$-WSPD of a set of disks is a $(1/\eps)$-WSPD for their centre points under the Euclidean distance.
A \emph{bichromatic Euclidean WSPD} of two sets $P,Q$ of disks is defined analogously but rather than covering all pairs of distinct disks in one set $P$, we must cover all pairs in $P \times Q$.
\end{definition}

\subparagraph{Remark on Euclidean WSPDs.}
If all disk centres lie very close to one another and $U$ is just a clique, then any $(1/\eps)$-WSPD of $U$ is a Euclidean $(1/\eps)$-WSPD of the disk centres, and vice versa. In other words, any dynamic algorithm that maintains a $(1/\eps)$-WSPD for $U$ must also support maintaining a Euclidean $(1/\eps)$-WSPD.
We had planned to use~\cite{callahan1995dealing,CallahanK95SODA} for this task, but a recent preprint~\cite{deBergCHR26} shows that these results are incorrect as written. To abstract away from this issue, we assume access to dynamic algorithms that maintain both ordinary and bichromatic Euclidean $(1/\eps)$-WSPDs explicitly. For $k$ disks, each maintains $O(\eps^{-2}k)$ pairs, uses $\tilde{O}(k)$ space, where the $\tilde{O}$ hides $\log$ factors, and takes $\rho\ge1$ amortised time per insertion or deletion. 
By the recent analysis of~\cite{deBergCHR26}, the current best algorithms for this task are as follows: 

On a Word-RAM, Fischer and Har-Peled~\cite{FischerH05} update the WSPD pairs of quadtree nodes in $O(\eps^{-2}(\log k+\log\eps^{-1})\log k)$ time with high probability. On a Real-RAM, Gao, Guibas, and Nguyen~\cite{GaoGN06} maintain a WSPD implicitly in
$O(\eps^{-2}\log\alpha)$ time per insertion or deletion, where $\alpha$
is the spread of the disk centres and is polynomially bounded in $k$.
We believe that their data structure can be adapted to maintain our
explicit $(1/\eps)$-WSPD with a small overhead, but consider that adaptation out of scope.

\subsection{Overview}

Our core idea is to divide the plane into small cells, which we call
\emph{proxy cells}. We store each disk in the cell that contains
its centre (breaking ties arbitrarily if a disk's centre lies on the boundary between cells). All disks stored in a cell form a clique in $U$.
We then construct a \emph{proxy graph} over these cells to maintain
connectivity between disks in different cells. This proxy graph has
one vertex per occupied cell and an edge between two cells if a disk
in one intersects a disk in the other.
We use this proxy graph to define our WSPD by distinguishing between
proxy cells that are \emph{close} and \emph{far}.
The distance between two cells is the minimum Euclidean distance
between any
point in one cell and a point in the other.

\begin{itemize}
    \item We define two proxy cells to be \emph{close} if they are at
    distance at most $1/2$. The cells are small enough that any two
    distinct disks in these cells are joined by an edge in $U$, so
    their shortest-path distance equals the Euclidean distance
    between their centres. For two distinct close cells storing
    disks $P$ and $Q$, we store a bichromatic Euclidean
    $(1/\eps)$-WSPD covering $P\times Q$. Within each cell, we store
    a Euclidean $(1/\eps)$-WSPD of its stored disks.

    \item We define two proxy cells to be \emph{far} if they are at
    distance greater than $1/2$. The vertices of the proxy graph lie on a grid. We adapt the
grid-graph construction to maintain a $(4/\eps)$-WSPD of the proxy graph.  For each pair $(A,B)$
    in the resulting WSPD, we replace each cell in $A$ and $B$ by
    all the disks stored in that cell. We omit pairs of singleton
    bags whose cells are close, since those disk pairs are already
    covered by some Euclidean WSPD.
\end{itemize}

As for the edge updates of Section~\ref{sec:overview}, we distinguish
four kinds of disk updates by how they change the connected components
of $U$.

\begin{itemize}
    \item \diskjoin{} inserts a disk that joins two or more components.
    \item \diskadd{} inserts a disk that meets at most one component.
    \item \diskcut{} deletes a disk, splitting its component into two
    or more components.
    \item \diskremove{} deletes a disk, leaving at most one component
    in place of its former component.
\end{itemize}

The following running times follow from the assumed Euclidean WSPD algorithms and from the fact that a disk can join only a constant number of connected components in $U$.

\begin{theorem}\label{thm:udg_time}
For a unit disk graph, we can dynamically maintain an explicit $(1/\eps)$-WSPD
under disk insertions and deletions in either model of computation
described in Section~\ref{sec:udg-maintenance}.
Our WSPD has $O(\eps^{-4}N\log N)$ pairs, where $N$ is the current number of disks.

Let an inserted disk meet $\ell$ components of $U$, or a deleted disk leave $\ell$ nonempty
components in place of its own, and let their sizes be $m_1\ge\cdots\ge m_\ell$, with $m_i=0$ for $i>\ell$.
Let $n:=m_1$ be the size of the largest component.
The amortised disk-update times are as follows.
\begin{itemize}
 \item \casename{join} or \casename{cut}, where $\ell\ge2$:
    $O(\eps^{-8}(\rho+\sqrt n+m_2)\log^2 N)$.
 \item \casename{add} or \casename{remove}, where $\ell\le1$: $O(\eps^{-8}(\rho+\sqrt n)\log^2 N)$,
    and $O(\eps^{-3}\rho\log^2 N)$ if the spanning forest of the proxy graph (Section~\ref{sec:udg-cells}) stays the same
    throughout the update.
\end{itemize}
\end{theorem}

We again note that certain graph data structures such as~\cite{HolmLT01} do not immediately support having varying input sizes $N$.
These instead need a data structure of $\hat N$ vertices where $\hat N$ is an over-estimation of the number of graph vertices. 
Since our running times are amortised, we can use the standard and classical doubling trick~\cite{Overmars83} to update $\hat N$ such that $\hat N/4\le N\le\hat N$ at all times. We omit $\hat N$ from the stated disk-update bounds as the doubling trick allows us to apply all these data structures as though they support varying~$N$ at no asymptotic increase in the running time. 

\subparagraph{Simplifying the exposition with one layer of indirection.}
We explained that we have a proxy graph over the proxy cells, and that
we adapt the grid-graph construction to maintain
a WSPD of the proxy graph. For each pair $(A,B)$ that we keep in the
resulting WSPD, we replace each proxy cell in $A$ and $B$ by all the disks
stored in that cell. We support this operation \emph{explicitly}. When
we build or free a bag, we join or detach copies of the doubly linked
lists of its cells in constant time per cell.

For the sake of exposition, we postpone this step. We first maintain
the bags $A$ and $B$ as lists of proxy graph vertices. Each vertex
points to the doubly linked list of disks in its cell, giving one
layer of indirection.
Sections~\ref{sec:udg-cells} to~\ref{sec:udg-maintenance} define and
maintain the WSPD using this representation.
Section~\ref{sec:udg-explicit} then shows how to store each bag as a
list of its disks.

\subsection{The proxy graph}\label{sec:udg-cells}

We divide the plane into a grid of square cells of side length $h = \eps /16$ called \emph{proxy cells}. These cells thus have diameter $\sqrt2h\le\eps/8$.  A cell \emph{stores} the disks whose centres lie in it. If a disk's centre lies in multiple cells, then we break ties arbitrarily. 
Write $V[c]$ for
the disks that are stored in a cell $c$ and $V[A]=\bigcup_{c\in A}V[c]$ for the disks that are stored in a set $A$ of cells. A cell is
occupied if it holds a disk. 

\begin{definition}
    We define the \emph{proxy graph} $\grid$ as a graph which has exactly one vertex per occupied cell. There is an edge called a \emph{cell edge} between two
distinct cells if a disk of one intersects a disk of the other.
\end{definition}
Since the disks of a cell form
a clique, the components of $\grid$ correspond to those of $U$. 

\begin{figure}
    \centering
    \includegraphics{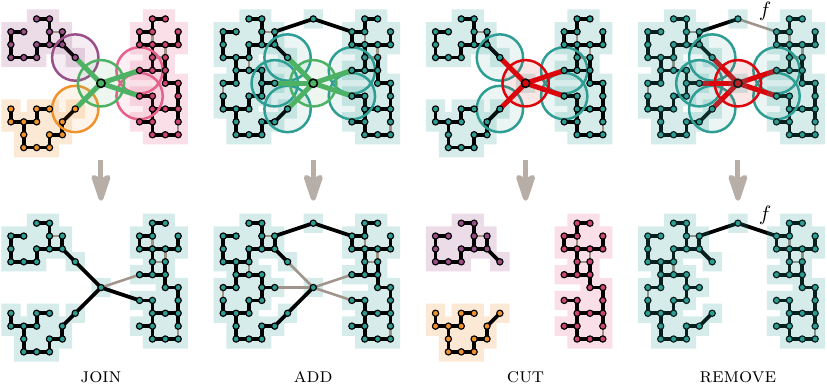}
    \caption{The four kinds of disk updates on the proxy graph $\grid$.
    The thick black edges show an arbitrary spanning tree of each component and the union of these spanning trees is the forest $F$. }
    \label{fig:udg-updates}
\end{figure}

 Figure~\ref{fig:udg-updates}
shows how the four disk updates can change the proxy graph (Figure~\ref{fig:udg-updates} draws the proxy graph like a grid graph, but it need
not be one). A cell edge can join two cells whose centres are up to $1+\sqrt2h$ apart, while the
cells have side length $h=\eps/16$, so a proxy cell can have $\Theta(\eps^{-2})$ neighbours in the proxy graph. 
We show that, to such a graph, our dynamic algorithm to maintain a $(1/\eps)$-WSPD of a grid graph still applies.
This is because both the grid graph and the proxy graph share the necessary properties for our graph-based $(1/\eps)$-WSPD, which can be essentially defined from a spanning forest $\forest$.

\subparagraph*{The spanning forest.}
As in Section~\ref{sec:overview}, we maintain a spanning forest
$\forest$ of $\grid$ using the structure of~\cite{HolmLT01}.
We give each cell edge length one. We write $d_\forest$ for the
shortest-path distance in $\forest$ and $\diam_\forest(A)$ for the
diameter of a set of cells $A$ in this metric.

\subparagraph*{Manhattan distance.}
We use half the Manhattan distance between cell centres to bound
their distance in the proxy graph from below.
For cells $c,c'$ with centres $z_c,z_{c'}$, write
$d_1(c,c')=\lone{z_c-z_{c'}}$. For sets of cells $A,B$, write
$d_1(A,B)=\min\limits_{c\in A,\,c'\in B}d_1(c,c')$.
The proxy graph has the following three properties.

\begin{enumerate}[(i)]
    \item\label{itm:one} The centres of adjacent cells are at Euclidean distance
    at most $1+\sqrt2h$, so their Manhattan distance is at most
    $\sqrt2(1+\sqrt2h)<2$. Thus the length of any path between two
    cells in $\grid$ is at least half their $d_1$-distance. We use this
    lower bound to certify pairs.
    \item A ball of radius $R\ge1$ in $d_1$ contains
    $O(\eps^{-2}R^2)$ cells because their centres lie on a grid of
    spacing $h=\eps/16$. We use this bound to count recursive calls
    in Lemma~\ref{lem:udg-cellpairs}.
    \item All neighbours of a cell lie in its $d_1$-ball of radius
    two. Hence the maximum degree is bounded by
    $\Delta=O(\eps^{-2})$, where we take $\Delta\ge1$.
\end{enumerate}

\subparagraph*{Piece partitions.}
Fix a tree $T$ of $\forest$. As in Section~\ref{app:adaptive},
we store a size $s$ for $T$ and keep its number of cells between
$s/2$ and $2s$. We construct a piece partition of $T$ using
Lemma~\ref{lem:piecepartition} with minimum piece size
$\lceil\sqrt s\rceil$. If $T$ has fewer cells, use $T$ as the only
piece. Because the maximum degree of $T$ is $O(\eps^{-2})$,
each piece consists of at most $(O(\eps^{-2})+1)\lceil\sqrt s\rceil$ cells.
We then construct the hierarchy $\Hc(P)$ for each piece. 
For algorithmic convenience, we extend the hierarchy $\Hc(P)$ of each piece $P$
to level $\lceil\log(4N)\rceil$
by adding a single cluster equal to $P$ at each level above $\lceil\log|P|\rceil$.
As in Section~\ref{app:adaptive}, we store these additional levels implicitly.

\subparagraph*{Constructing the WSPD.}
Just as for grid graphs, we construct our $(1/\eps)$-WSPD from the trees in the forest $\forest$ and their hierarchies. 
Consider a tree $T$ of $\forest$.
For every unordered pair of distinct pieces $P,Q$ in $T$, 
call $\cross(P,Q)$. For every piece $P$, also call $\cross(P,P)$. We denote the output by $\Pcal_\grid$.
As in Section~\ref{sec:static_construct}, we call these the top-level calls.
We start each top-level call $\cross(P,Q)$ at level
$\lceil\log\max\{|P|,|Q|\}\rceil$. Above this level, each input has a
single child equal to itself. If the separation test succeeds at a
skipped level, it also succeeds at the starting level, so the output
is the same.

Fix a piece $P$. If it is the only piece in its tree, there is only one
top-level call involving~$P$, namely $\cross(P,P)$. Otherwise, each piece in its tree contains at least
$\lceil\sqrt s\rceil$ cells. Thus there are at most
$2s/\lceil\sqrt s\rceil\le 2|P|$ top-level calls involving $P$.

We run $\cross$ with parameter $\eps/4$, adjusting the separation test to account for property~(\ref{itm:one}). For two distinct level-$j$
clusters $A,B$ with $j>0$, the \emph{separation test} checks whether
\[
  d_1(\topof(A),\topof(B))
  \ge \frac{2^{j+4}}{\eps/4}=\frac{2^{j+6}}{\eps}.
\]
If the test succeeds, $\cross$ outputs $(A,B)$. Otherwise, it calls
$\cross$ on every child of $A$ paired with every child of $B$.
To see why the test suffices, recall from Lemma~\ref{lem:hier} that
each cluster has forest diameter less than $2^{j+2}$, and each cell
is at forest distance less than $2^{j+1}$ from its cluster's top.
By property~(\ref{itm:one}) of the proxy graph, the $d_1$-distance from each cell to its cluster's top is less than $2^{j+2}$. Thus, if the test succeeds,
$
  d_1(A,B)
  \ge d_1(\topof(A),\topof(B))-2^{j+3}
  \ge \frac{2^{j+6}}{\eps}-2^{j+3}
  \ge \frac{8}{\eps}\,2^{j+2}$. 
At level zero, $\cross$ outputs every pair of distinct input
singletons directly, since both have forest diameter zero.
Thus every pair $(A,B)\in\Pcal_\grid$ satisfies
\begin{equation}\label{eq:udg-proxy-separation}
  \max\{\diam_\forest(A),\diam_\forest(B)\}
  \le \frac{\eps}{8}d_1(A,B).
\end{equation}
By property~(\ref{itm:one}), $d_1(A,B)\leq 2d_G(A,B)$, so $\Pcal_\grid$ is a $(4/\varepsilon)$-WSPD of the proxy graph.
The parameter $\eps/4$ leaves room for the increase in bag diameter
when we replace cells by their disks (Lemma~\ref{lem:udg-far}).

\subsection{The pairs of the WSPD}\label{sec:udg-pairs}

Given the $(4/\eps)$-WSPD $\Pcal_\grid$ of the proxy graph from
Section~\ref{sec:udg-cells}, we construct the pairs of our $(1/\eps)$-WSPD~$\Pcal$ of $U$ as follows: 
For each occupied cell $c$, we include the pairs of a Euclidean
$(1/\eps)$-WSPD of $V[c]$. For each unordered pair of distinct close
occupied cells $c,c'$, we include the pairs of a bichromatic Euclidean
$(1/\eps)$-WSPD of $V[c]$ and $V[c']$. 
We do not include a pair $(V[A],V[B])$ in $\Pcal$ for every pair of proxy bags $(A,B)\in\Pcal_\grid$. 
Observe the following:

\begin{lemma}\label{lem:udg-close}
Let $(A,B)\in\Pcal_\grid$. If $c\in A$ and $c'\in B$ are close,
then $A=\{c\}$ and $B=\{c'\}$.
\end{lemma}
\begin{proof}
The union of $c$ and $c'$ has diameter at most $1/2+2\sqrt2h<1$.
Thus every disk in $c$ intersects every disk in $c'$, so $cc'$ is
a cell edge and $d_1(c,c')<2$ by property~(\ref{itm:one}).

Suppose $\cross$ outputs $(A,B)$ at level $j>0$. Each of $c$ and
$c'$ is at $d_1$-distance at most $2^{j+2}$ from the top of its
cluster. By the triangle inequality,
\[
d_1(\topof(A),\topof(B)) < 2^{j+3}+2 < 2^{j+6}/\eps.
\]
The separation test therefore fails at level $j$. Thus $\cross$
outputs $(A,B)$ at level zero, where both bags are singletons.
\end{proof}

For every pair $(A,B)\in\Pcal_\grid$, we first check if $A$ and $B$ are singletons that are close. If so, then we discard the pair, as by their closeness, all pairs $(u, v) \in V[A] \times V[B]$ are covered by some Euclidean $(1/\eps)$-WSPD. For every other pair  $(A,B)\in\Pcal_\grid$, we add $(V[A], V[B])$ to $\Pcal$.

\begin{lemma}\label{lem:udg-far}
$\Pcal$ is a $(1/\eps)$-WSPD of the unit disk graph $U$.
\end{lemma}

\begin{proof}

We next show that $\Pcal$ covers every pair of distinct disks in the
same component of $U$ exactly once. Fix two such disks $x,y$, and let
$c,c'$ be their cells.
If $c=c'$ then the Euclidean WSPD of $V[c]$
covers $x,y$ exactly once. If $c \neq c'$ and they are close, their bichromatic
Euclidean WSPD covers $x,y$ exactly once.
Moreover, Lemma~\ref{lem:udg-close} shows that the only pair $(A,B)\in\Pcal_\grid$ that covers $(c, c')$ can be the pair with $A = \{ c \}$ and $B = \{ c' \}$ and such singleton close pairs are manually removed by our algorithm. 
Finally, suppose $c$ and $c'$ are far. Since the components of
$\grid$ correspond to those of $U$, there is a unique pair
$(A,B)\in\Pcal_\grid$ covering~$c,c'$. We include $(V[A],V[B])$ in
$\Pcal$. The Euclidean WSPDs within cells and between close cells
cover only the first two cases. Thus $\Pcal$ covers $x,y$ exactly
once.

It remains to show that every pair in $\Pcal$ is \WS in $U$.
The disks of one cell, or of two close cells, form a clique in $U$.
Their distances in $U$ equal the Euclidean distances between their
centres, so the pairs from the Euclidean WSPDs within cells and
between close cells are \WS in $U$.

Consider a pair $(V[A],V[B])$ that we include from $\Pcal_\grid$.
Fix disks $x\in V[A]$ and $y\in V[B]$ with cells $c\in A$ and
$c'\in B$. By Lemma~\ref{lem:udg-close}, these cells are far, so
$\ltwo{x-y}>1/2$. Each disk centre is within $\sqrt2h/2$ of its
cell centre. Since $\sqrt2h\le1/8$, the triangle inequality gives
\[
\ltwo{z_c-z_{c'}}\le \ltwo{x-y}+\sqrt2h
    \le \tfrac54\ltwo{x-y}.
\]
For any vector $v$ in the plane, $\lone{v}\le\sqrt2\ltwo{v}$. Hence
\[
d_1(c,c')
    \le {\sqrt2}\ltwo{z_c-z_{c'}}
    \le \tfrac{5\sqrt2}{4}\ltwo{x-y}
    \le 2\ltwo{x-y}.
    \]
Every path in $U$ from $x$ to $y$ has length at least $\ltwo{x-y}$.
Taking the minimum over $x\in V[A]$ and $y\in V[B]$ gives
$
d_U(V[A],V[B])\ge \max\{\tfrac{1}{2}d_1(A,B),\tfrac{1}{2}\}$.

We next bound the diameters of the two bags from above. Fix two disks
in $V[A]$, and let~$k$ be the number of cell edges on the path in
$\forest$ between their cells. For each cell edge on this path,
choose an edge of $U$ between disks in its two cells. To obtain a walk
between the two fixed disks, we use these $k$ edges and join their
endpoints within each cell along the path. The walk uses at most $k$
edges of length at most one between cells and at most $k+1$ edges of
length at most $\sqrt2h$ within cells. Its length is therefore at most
$k+(k+1)\sqrt2h\le 2k+\sqrt2h$. Both disks lie in $V[A]$, so their cells lie in $A$, and the forest
path between them has $k\le\diam_\forest(A)$ edges. It follows that  $\diam_U(V[A])\le 2\diam_\forest(A)+\sqrt2h$. The same bound
holds for $B$.

Combining the diameter bounds with~\eqref{eq:udg-proxy-separation}
gives
\[
  \max\{\diam_U(V[A]),\diam_U(V[B])\}
  \le \frac{\eps}{4}d_1(A,B)+\sqrt2h
  \le \eps\,d_U(V[A],V[B]).
\]
The last inequality uses $\tfrac{1}{2}d_1(A,B)\le d_U(V[A],V[B])$ and
$\sqrt2h\le\eps/8\le(\eps/4)d_U(V[A],V[B])$.
Thus $(V[A],V[B])$ is \WS in $U$.
\end{proof}

\subsection{Maintaining the WSPD}\label{sec:udg-maintenance}

Inserting or deleting a disk can change more than one edge of~$U$
at once. The proxy graph, however, changes by at most $O(\eps^{-2})$ edges. Before doing any edge updates, though, we must first find the cell in the regular size-$h$ grid that contains the disk centre. 

On a Word-RAM, we assume that, after scaling, the coordinates, $h$, and the disk
diameter are word-sized integers. We find the
cell in constant time by dividing each coordinate by $h$ and rounding.

On a Real-RAM, the input coordinates may be arbitrary real values and the floor operation is unavailable~\cite{deBergCHR26}.
Other bit-level operations that would identify the grid cell containing the centre are also not available~\cite{deBergCHR26}, and so all we can do is search for the correct cell. Assuming bounded spread does not aid in this task, as even a point set of bounded spread can have arbitrarily large
coordinates, since translating the points preserves the ratio of
the largest to the smallest distance between them.
We therefore assume either a Word-RAM or a Real-RAM with input
coordinates of absolute value $O((N+1)^c)$ for some fixed constant $c$.
In the latter case, we can find the grid cell of side length $h$ that
contains a point in $O(\log(N/\eps))$ time by binary search.

\subparagraph*{Finding the candidate cells.}
Given the cell $c$ that holds the updated disk, we wish to scan the grid to
enumerate the $O(\eps^{-2})$ other occupied cells at distance at most one from
$c$. Only these cells can hold a disk that intersects a disk stored in $c$.
Each such cell can be looked up in $O(\log(N/\eps))$ time simply by simulating inserting a point inside that cell. 

\subparagraph*{Updating the Euclidean WSPDs.}
We keep a Euclidean WSPD for each occupied cell and a bichromatic
Euclidean WSPD for each pair of distinct close cells while either
cell is occupied.
A disk update in $c$ updates the WSPD of $c$ and the bichromatic WSPDs
for the close pairs involving $c$, which we can locate in $O(\eps^{-2} \log (N/\eps))$ time by the above.
Each disk lies in $O(\eps^{-2})$ Euclidean WSPDs, so the total number of disks stored in these Euclidean WSPDs is $O(\eps^{-2}N)$. In total, these WSPDs have $O(\eps^{-4}N)$ pairs. The data structures storing these pairs take by assumption  $\tilde{O}(\eps^{-4}N)$ space.
Updating these $O(\eps^{-2})$ WSPDs takes
$O(\eps^{-2}\rho)$ amortised time.

\subparagraph*{Finding the changed cell edges.}
We use the data structure from~\cite[Lemma~2.7]{BaumannKKKMRS24}
to maintain, for each pair of distinct proxy cells at distance at most
one, whether a disk in one cell intersects a disk in the other.
 For two sets of disks of equal radius whose centres
are separated by a horizontal or vertical line, the structure answers
this query in constant time and takes $O(\log^2 N)$ worst-case time per
disk update. On a disk update in $c$, query the $O(\eps^{-2})$
structures involving $c$ before and after updating them to find which
cell edges appear or disappear in $O(\eps^{-2} \log^2 N)$ time.
For all pairs $(c, c')$ that gained an edge (or lost an edge when deleting a disk), we invoke a cell edge insertion (or deletion) on the proxy graph.

Process the changed cell edges one at a time with the grid-graph
algorithm. This algorithm maintains a spanning forest $\forest$ of our proxy graph.
The structure of~\cite{HolmLT01} used by the grid-graph algorithm
assumes a fixed vertex set. As in Section~\ref{app:adaptive}, we use
the doubling trick~\cite{Overmars83} to support a varying vertex set.
There are $O(\eps^{-2})$ changed cell edges, so maintaining the
spanning forest takes $O(\eps^{-2}\log^2 N)$ amortised time per
disk update.

After each change to the spanning forest, we update the $(4/\eps)$-WSPD
of the proxy graph. Each intermediate proxy graph is a
subgraph of the old or new proxy graph and has the properties of
Section~\ref{sec:udg-cells}.
For each pair $(A,B)$ added to or deleted from $\Pcal_\grid$, add or
delete $(V[A],V[B])$ in $\Pcal$, except when $A$ and $B$ are singletons
whose cells are close.
The update time required for this update is analysed in the remainder of this section starting with the following lemma, which analyses the time to execute the calls to $\cross$ for a union of pieces $S$. 

\begin{lemma}\label{lem:udg-cellpairs}
Let $S$ be a union of pieces of the spanning forest $\forest$ of the
proxy graph. Suppose we are given all top-level calls with an input
piece contained in $S$. Executing them takes $O(\eps^{-4}|S|\log N)$
time and makes $O(\eps^{-4}|S|\log N)$ calls to $\cross$ in total.
They output exactly the pairs of $\Pcal_\grid$ with a bag contained
in $S$.
\end{lemma}

\begin{proof}
The proof follows that of Lemma~\ref{lem:piecepairs}, with cells in place of vertices.
The static algorithm obtains $\Pcal_\grid$ by running all top-level calls.
The given top-level calls are a subset of all top-level calls, and we claim that this subset outputs exactly the pairs of $\Pcal_\grid$
with a bag contained in $S$. Consider one such call $\cross(P,Q)$,
and suppose by symmetry that $P\subseteq S$. Each recursive step
passes to children contained in their parent clusters, so every pair
it outputs has one bag contained in $P$ and hence in $S$. Conversely,
if a pair of $\Pcal_\grid$ has a bag contained in $S$, then the piece
containing that bag meets $S$. Since $S$ is a union of pieces, the
whole piece is contained in $S$, so the top-level call that produced
the pair is among the given calls.

What remains is to bound the number of calls and the time spent.
There are at most~$2|S|$ top-level calls. To see this, fix a piece
$P\subseteq S$. Its possible partners are the pieces in its tree,
including $P$ itself. If $P$ is the only piece, there is just one
partner. Otherwise, every piece in the tree has at least
$\lceil\sqrt s\rceil$ cells, where $s$ is the stored size of the tree. The tree has at most $2s$ cells and therefore at most
$2s/\lceil\sqrt s\rceil\le 2|P|$ pieces. Thus each $P\subseteq S$
has at most $2|P|$ partners, and summing over these pieces gives
the bound on the number of top-level calls.

To count the number of recursive calls at level $j$, we bound how far apart
their input clusters can be. For a recursive call $\cross(A,B)$
with $A\ne B$, our first claim is that every cell of $B$ is within $d_1$-distance
$O(2^j/\eps)$ of every cell of $A$. 
Fix a cluster $A$ at level $j$. To count its partners $B\ne A$ in
recursive calls, we show that they all lie in a $d_1$-ball of radius
$O(2^j/\eps)$ around any cell of $A$. Consider a recursive call
$\cross(A,B)$ with $A\ne B$ and let $\cross(C,D)$ be its parent call.
By \propref{it:P2} of Lemma~\ref{lem:hier} and property~(\ref{itm:one})
of the proxy graph, $C$ and $D$ have $d_1$-diameter $O(2^j)$. If
$C=D$, this bounds the distance between any cell of $A$ and any cell
of~$B$. If $C\ne D$, the tops of $C$ and $D$ are at $d_1$-distance
$O(2^j/\eps)$ because the parent call failed the separation test.
The triangle inequality then gives the claimed bound.

To count how many partners $B$ fit in this ball, we bound how many
cells each contains. Let $s$ be the stored size of the tree containing
$A$. In each level-$j$ recursive call $\cross(A,B)$ with $B\ne A$,
each of $A$ and $B$ contains at least $\min\{2^j,\lceil\sqrt s\rceil\}$
cells. By \propref{it:P3} of Lemma~\ref{lem:hier}, a level-$j$ cluster
has at least $2^j$ cells unless it is a whole piece. A whole piece in
such a call has at least $\lceil\sqrt s\rceil$ cells, since its partner
lies in a different piece of the same tree.

Having bounded where the partners of $A$ lie and how many cells each
contains, we can bound their number. The partners $B\ne A$ are interior disjoint
and lie in a $d_1$-ball of radius $O(2^j/\eps)$ around a cell of $A$.
This ball contains $O(\eps^{-4}2^{2j})$ cells. The partners also lie
in the tree of $A$, which has at most $2s$ cells. If
$2^j\le\lceil\sqrt s\rceil$, we divide the ball bound by $2^j$ and get
$O(\eps^{-4}2^j)$ partners. Otherwise, we divide the tree bound by
$\lceil\sqrt s\rceil$ and get $O(\lceil\sqrt s\rceil)$ partners. If $A$
has a distinct partner, then $|A|\ge\min\{2^j,\lceil\sqrt s\rceil\}$,
so there are $O(\eps^{-4}|A|)$ partners in either case. Each partner
gives at most one call because the input pieces determine the top-level
call and only the call on the two parents can generate the pair, at most
once. The call $\cross(A,A)$ adds at most one. Every recursive call
at level $j$ uses at least one cluster contained in $S$, because one
of its top-level input pieces is contained in $S$. The level-$j$ clusters
in~$S$ partition $S$, so summing over them gives $O(\eps^{-4}|S|)$
recursive calls at level $j$.

There are at most $2|S|$ top-level calls and $O(\eps^{-4}|S|)$ recursive
calls at each of the $O(\log N)$ levels. Thus, there are $O(\eps^{-4}|S|\log N)$ calls in total.
Each invocation of $\cross$ takes constant time
plus constant time per recursive call it generates. Thus the number of
calls also bounds the
time spent executing them.
\end{proof}

We use $S$ to bound the time for one cell-edge update. 
\begin{lemma}\label{lem:udg-cell-update}
Each cell-edge update takes $O(\log^2 N)$ amortised time, with the
following additional amortised costs.
\begin{itemize}
    \item If the update joins two trees with $n$ and $m$ cells, where
    $n\ge m$, it takes an additional
    $O(\eps^{-4}(m+\eps^{-2}\sqrt n)\log N)$ time.
    \item If the update cuts a tree into two trees with $n$ and $m$ cells,
    where $n\ge m$, it takes an additional
    $O(\eps^{-4}(m+\eps^{-2}\sqrt n)\log N)$ time.
    \item If the update deletes a forest edge and replaces it, let $n$
    be the number of cells in its tree and set $m=0$. The additional
    time is $O(\eps^{-6}\sqrt n\log N)$.
\end{itemize}
\end{lemma}

\begin{proof}
Updating the forest $\forest$ takes $O(\log^2 N)$ amortised time. If the
forest stays unchanged, then $S=\emptyset$ and this is the entire cost.
Otherwise, let $s$ be the stored size of the larger tree before a join,
of the original tree before a cut, or of the affected tree in a
replacement. Since a cut starts with $n+m\le2n$ cells, in all three
cases $s\le4n$.

Start with $S=\emptyset$. Whenever we replace a piece from the
partition before the edge update, add all its cells to $S$.
\begin{itemize}
\item If the update joins two trees, include the smaller tree and the
piece of the larger tree containing the endpoint of the inserted edge.
Repartition the smaller tree with minimum piece size
$\lceil\sqrt s\rceil$, then apply $\link$.

\item If the update cuts a tree into two, include all old pieces that
meet the smaller resulting tree. Any old piece that meets both trees
contains the deleted edge. As in Section~\ref{app:adaptive}, first apply $\unlink$, which repairs the part of such a piece in the larger tree and replaces at most one more piece there. Repartition the smaller tree with minimum
piece size $\lceil\sqrt m\rceil$.
    \item If the deleted forest edge is replaced, include the piece of
    each endpoint of the replacement edge if that piece was unchanged
    by $\unlink$. Then apply $\link$.
\end{itemize}
Beyond the $m$ cells counted in a \casejoin or \casecut, $S$ contains cells of
at most a constant number of pieces, each of size $O(\eps^{-2} \sqrt s)$.
Thus $|S|=O(\eps^{-2} \sqrt s+m)$. Finding the smaller tree and updating
the pieces, hierarchies, and piece trees takes $O(\eps^{-2} |S|\log N)$
time. The repairs preserve $S$ as a union of pieces, so we redo the
calls involving $S$ as in Lemma~\ref{lem:update-wspd}. Finding these
calls takes $O(|S|\log N)$ time as in Lemma~\ref{lem:rebuilding}, and
Lemma~\ref{lem:udg-cellpairs} bounds the time to delete their old
output and compute their new output by $O(\eps^{-4}|S|\log N)$.

After a \casejoin or \casecut, rebuild the tree that inherited $s$ if its size
is no longer in $[s/2,2s]$. 
We rebuild the pieces, their hierarchies, and the search trees for
all $O(s)$ cells of the tree, and redo all its top-level calls.
The counting argument of Lemma~\ref{lem:udg-cellpairs} gives
$O(\eps^{-4}s)$ calls per level. We visit only $O(\log s)$ levels
because we skip the added levels, so the full rebuild takes
$O(\eps^{-4}s\log s)$ time.
As in Section~\ref{app:adaptive}, we charge this to the at least
$s/2$ cells added or removed since $s$ was set. This adds
$O(\eps^{-4}m\log s)$ amortised time per \casejoin or \casecut. Noting that $s\le2N$ and $s\le4n$ gives the stated costs.
\end{proof}

\noindent
With all these lemmas, we are ready to prove Theorem~\ref{thm:udg_time}, if we accept an \emph{implicit} solution. See the discussion at the start of this section about adding one level of indirection.

\begin{proof}[Proof of Theorem~\ref{thm:udg_time} (implicit)]
Correctness follows from Lemmas~\ref{lem:udg-far} and~\ref{lem:update-wspd}
and the Euclidean WSPD updates above. Taking $S$ to be all occupied
cells in Lemma~\ref{lem:udg-cellpairs} gives $O(\eps^{-4}N\log N)$ proxy
pairs. Together with the $O(\eps^{-4}N)$ Euclidean pairs, this gives
$O(\eps^{-4}N\log N)$ pairs in $\Pcal$.

Consider a disk update that changes at least one cell edge, so $n\ge1$.
Each of the $\ell$ connected components of $U$ met by the inserted
disk or left by the deleted disk must have a disk that intersects
the updated disk. The centres of these $\ell$ disks lie within
distance one of the centre of the updated disk and are pairwise more
than one apart, since they belong to different connected components.
Via the standard unit-disk packing argument, we obtain that $\ell\le5$.
Let these components have sizes $n=m_1\ge m_2\ge\cdots\ge m_\ell$.

For a \diskjoin or \diskcut, at most five disk components are involved,
each with at most $n$ disks. Including the updated disk, there are at
most $5n+1$ disks, so every tree involved has at most $5n+1$ cells.
The cells of the largest component stay connected throughout the
update. Thus at least one side of each cell-edge \casejoin or \casecut contains
only cells from the other components, plus possibly the cell of the
updated disk. There are at most four other components, each with at
most $m_2$ disks, so this side has at most $4m_2+1$ cells.  Applying Lemma~\ref{lem:udg-cell-update} to the
$O(\eps^{-2})$ changed cell edges and adding the earlier costs gives
$O(\eps^{-8}(\rho+\sqrt n+m_2)\log^2 N)$ amortised time.

For an \diskadd or \diskremove, $m_2=0$. If any cell edges change,
the same calculation as above then gives $O(\eps^{-8}(\rho+\sqrt n)\log^2 N)$
amortised time. If the spanning forest stays unchanged throughout
the update, the local work and the $O(\log^2 N)$ amortised time per
changed cell edge together take $O(\eps^{-3}\rho\log^2 N)$
amortised time.
\end{proof}

\subsection{Storing the bags explicitly}\label{sec:udg-explicit}

So far, we have assumed that we have access to an explicit  Euclidean $(1/\eps)$-WSPD. But our WSPD that we maintain for the proxy graph used one layer of indirection. Indeed, we represented a bag
$V[A]$ by an explicit list $A$ of proxy graph vertices, and each proxy graph vertex points
to the doubly linked list of disks in its cell.

In this section, we show that we can store the pairs of bags more explicitly. In particular, we can store each set $V[A]$
as an explicit doubly linked list of disks. 
For each proxy cell, we keep one doubly linked copy of its disk list
per hierarchy level, up to $\lceil\log(4\hat N)\rceil$ where $\hat N$ denotes the `fixed' upper bound on the number of disks $N$. Recall that $\hat N  \in \Theta(N)$ and that if $N$ gets too big or too small, we recompute $\hat N$ and rebuild the entire data structure. 

To build a new
list for a level-$j$ cluster $A$, we concatenate the level-$j$ copies
of the cells in~$A$. Before rebuilding the hierarchy of the piece containing $A$, we undo
these joins so that the cell lists can be reused in the new hierarchy. We keep pointers to both ends of each copy, so joining or
separating it takes constant time per cell.

\begin{lemma}\label{lem:udg-explicit}
For each cluster $A$ in a piece hierarchy of the proxy graph, we
maintain $V[A]$ as a doubly linked list of disks. The disk lists use
$O(N\log N)$ space. Inserting or deleting a disk in its cell's list
and all its copies takes $O(\log N)$ amortised time.

A cell-edge update that changes the spanning forest incurs the
following additional amortised time for maintaining the disk lists.
\begin{itemize}
    \item If the update joins two trees with $n$ and $m$ cells, where
    $n\ge m$, the additional time is
    $O((m+\eps^{-2}\sqrt n)\log N)$.
    \item If the update cuts a tree into two trees with $n$ and $m$
    cells, where $n\ge m$, the additional time is
    $O((m+\eps^{-2}\sqrt n)\log N)$.
    \item If the update deletes a forest edge and replaces it, let
    $n$ be the number of cells in its tree. The additional time is
    $O(\eps^{-2}\sqrt n\log N)$.
\end{itemize}
Adding or deleting a proxy WSPD pair takes constant additional time
once its two bag lists are available.
\end{lemma}

\begin{proof}
We build the disk lists of each piece when we construct its hierarchy.
A disk update changes the contents of one cell. A cell-edge update
can replace pieces and change which cells belong to a bag. We use
the copies described above to maintain the disk lists in both cases.

Fix a cluster $A$ in the hierarchy. If $A=\{c\}$, use the disk list
of $c$ for $V[A]$. If $A$ has one child, use its child's list, since
it contains the same cells. If $A$ has several children and is at
level $j$, concatenate the level-$j$ copies of the lists of its
cells. The clusters at each level are disjoint, so each copy is used
in at most one concatenation. Since $\hat N=\Theta(N)$, the copies
take $O(N\log N)$ space.

When we insert or delete a disk, we update the disk list of its cell
and all $O(\log N)$ copies. Each disk stores pointers to its entries,
so each list update takes constant time. Every bag containing the
cell uses one of these lists, so this updates all such bags in
$O(\log N)$ time.

For a cell-edge update that changes the forest, use $S$ and $s$ as
defined in the proof of Lemma~\ref{lem:udg-cell-update}. The set $S$
contains the cells of the pieces replaced before any full tree
rebuild, including all cells of the smaller tree in a \casejoin or \casecut.
We separate the cell lists concatenated for the old hierarchies
and concatenate them according to the new hierarchies. We separate
and rejoin at most one list per cell in $S$ per level, so this takes
$O(|S|\log N)$ time. Adding or deleting a proxy WSPD pair takes
constant additional time, since its record holds two pointers to
bag lists.

If the update triggers a full tree rebuild, the tree has $O(s)$
cells, and each piece hierarchy has $O(\log s)$ levels before it is
extended to level $\lceil\log(4N)\rceil$. At each added level, the
entire piece is the only cluster and uses its child's list.
Rebuilding the disk lists therefore takes $O(s\log s)$ time.
The same charge as in Lemma~\ref{lem:udg-cell-update} adds
$O(m\log s)$ amortised time per \casejoin or \casecut. This fits within
$O(|S|\log N)$ since $m\le |S|$ and $s\le 2N$. That proof also gives
$|S|=O(m+\eps^{-2}\sqrt s)$ and $s\le4n$. Substituting these bounds,
with $m=0$ for a replacement, gives the stated cell-edge update times.

When the doubling trick changes $\hat N$, adjusting the copies takes
$O(\hat N\log\hat N)$ time. We charge this to $\Omega(\hat N)$ disk
updates. Together with updating the copies of the changed cell, this
gives $O(\log N)$ amortised time per disk update.
\end{proof}

\begin{proof}[Proof of Theorem~\ref{thm:udg_time} (continued, explicit)]
We use the explicit bags and pairs of the Euclidean WSPDs directly.
For each proxy pair $(A,B)$ used to form $\Pcal$, we store two
pointers to the disk lists $V[A]$ and $V[B]$ maintained by
Lemma~\ref{lem:udg-explicit}. The correctness and the bound of
$O(\eps^{-4}N\log N)$ pairs follow from the implicit proof.

By Lemma~\ref{lem:udg-explicit}, updating the disk list of the changed
cell and its copies adds $O(\log N)$ amortised time per disk update.
When cell edges change, every tree involved has at most $1+5n$ cells,
and the smaller side of a join or cut has at most $1+4m_2$ cells.
Applying Lemma~\ref{lem:udg-explicit} to the $O(\eps^{-2})$ changed
cell edges therefore gives
\[
O\bigl((\eps^{-4}\sqrt n+\eps^{-2}m_2)\log N\bigr)
\]
amortised time for the disk lists, since $n\ge1$ in this case.
The constant additional time to add or delete each pointer pair
fits within the time already charged for adding or deleting that
pair in the implicit proof.

Adding these costs gives $O(\eps^{-8}(\rho+\sqrt n+m_2)\log^2 N)$
amortised time for a \diskjoin or \diskcut. For an \diskadd or
\diskremove, $m_2=0$, giving
$O(\eps^{-8}(\rho+\sqrt n)\log^2 N)$ amortised time. If the spanning
forest stays the same throughout the disk update, the only additional
work is the $O(\log N)$ time for the lists of the changed cell, so
the total is $O(\eps^{-3}\rho\log^2 N)$ amortised time.
\end{proof}

\bibliographystyle{plainurl}
\bibliography{references}

\subparagraph{AI statement.}
The core ideas and the research direction in this paper are entirely due to the authors. 
We used ChatGPT Astra 6.2 and Claude Opus 5.5 to assist in proving results, searching the literature, proofreading, and editing. We also used ChatGPT, Claude, and Google DeepReview to check the proofs for errors, and all three certified the results as correct. The authors have spent considerable effort in proving theorems, proofreading, and editing, and we take full responsibility for the correctness of the paper.

\newpage

\appendix
\section{Specification for degenerate cases}\label{app:degenerate}

This appendix fixes the degenerate cases: empty structures, singletons and missing components.
\begin{itemize}
\item Throughout, $\log x$ denotes $\max\{1,\log_2 x\}$. In particular, a singleton tree has stored size $s=1$, and the choice $K=\lceil\eps\sqrt{s/\log s}\rceil$ of Section~\ref{app:adaptive} gives $K=1$.
\item Component sizes that do not exist are zero. In Theorem~\ref{thm:udg_time}, $m_i=0$ for $i>\ell$, so a disk that meets no other disk, when inserted or deleted, has $\ell=0$ and $n=m_1=m_2=0$.
\item Inserting or deleting an isolated vertex of a grid graph takes $O(\log^2 N)$ amortised time, also where a bound in terms of $n$ and $m$ would vanish because $n=m=0$.
\item In the doubling trick of Sections~\ref{app:adaptive} and~\ref{sec:udg}, we keep $\hat N\ge2$ and $\hat N/4\le\max\{1,N\}\le\hat N$; a rebuild sets $\hat N=\max\{2,2N\}$, and an insertion that would make $N$ exceed $\hat N$ first triggers the rebuild, so that a free slot exists.
\end{itemize}

\end{document}